%% file: main.tex
\documentclass[aps,prl,10pt,twocolumn,superscriptaddress,showpacs,amsmath,amssymb,nofootinbib]{revtex4-2}

\usepackage{graphicx}
\usepackage{bm}
\usepackage{booktabs}
\usepackage{longtable}
\usepackage[dvipsnames]{xcolor}
\usepackage[colorlinks=true,linkcolor=MidnightBlue,citecolor=MidnightBlue,urlcolor=MidnightBlue]{hyperref}

\newcommand{\z}{\zeta}
\newcommand{\cL}{\mathcal{L}}
\newcommand{\cO}{\mathcal{O}}
\newcommand{\avg}[1]{\langle #1\rangle}
\newcommand{\hs}{\hat\sigma}

\begin{document}

\title{AdS Virasoro-Shapiro Order 3: Return of the Integrability}

\author{Simon Ekhammar}
\affiliation{Department of Mathematics, King's College London, Strand, London WC2R 2LS, United Kingdom}
\author{Alessandro Georgoudis}
\affiliation{Department of Mathematics, City St George's, University of London, Northampton Square, London EC1V 0HB, United Kingdom}
\author{Nikolay Gromov}
\affiliation{Department of Mathematics, King's College London, Strand, London WC2R 2LS, United Kingdom}
\author{Tobias Hansen}
\affiliation{Department of Mathematical Sciences, Durham University, Stockton Road, Durham DH1 3LE, United Kingdom}

\date{\today}

\begin{abstract}
The AdS Virasoro-Shapiro amplitude has long supplied data for integrability; here integrability returns the favour. We determine the third curvature correction to the four-graviton amplitude of type~IIB string theory on AdS$_5\times$S$^5$. Unlike at lower orders, the result is not fixed by the bootstrap alone: we complete it with world-sheet data, a new structural high-energy constraint, observed universality of the leading zeta terms of some conformal data, and, crucially, the dimensions of various states 
and the slope of the structure constants of twist-two operators from integrability. Two low-energy coefficients matching localisation and the third-order structure constants of the two lightest twist-two operators, Konishi and its spin-four partner, serve as highly non-trivial tests. We also obtain a new correction to the energy-energy correlator and a wealth of new conformal data.
\end{abstract}
\maketitle


Despite being a theory of quantum gravity, string theory has proved notoriously difficult to study on curved backgrounds. Even in the maximally supersymmetric case AdS$_5\times $S$^5$, Ramond--Ramond flux has long hindered direct world-sheet computations. Instead, progress has come from two complementary directions: integrability and the bootstrap.

Integrability has provided unprecedented control over the string spectrum: the quantum spectral curve (QSC)~\cite{Gromov:2013pga,Gromov:2014caa} allows one to compute the energies of individual string states at any value of the string tension. More recently, combining the QSC with the hexagon formalism~\cite{Basso:2015zoa,Basso:2022nny,Basso:2025mca} and insights from separation of variables~\cite{Gromov:2016itr,Ryan:2018fyo,Cavaglia:2019pow,Bercini:2022jxo,Bargheer:2026kon,Lefundes:2026smg,Bercini:2026dmp} has extended the reach of integrability beyond the spectrum, enabling the computation of a large class of three-point functions of massive string states at finite coupling~\cite{Ekhammar:2026sli}, including in the large-spin limit~\cite{Georgoudis:2026flq}.

In parallel, the world-sheet bootstrap~\cite{Alday:2022uxp,Alday:2022xwz,Alday:2023jdk,Alday:2023mvu} has made it possible to reconstruct string scattering amplitudes in curved backgrounds from constraints on four-point functions. A prominent example is the AdS Virasoro-Shapiro amplitude, the generalisation of the celebrated four-graviton amplitude to AdS$_5\times $S$^5$.
Through the AdS/CFT correspondence, it is related to the four-point function of stress-tensor multiplet primaries in planar $\mathcal N=4$ super Yang--Mills theory by a Mellin and a Borel transform~\cite{Penedones:2010ue,Alday:2026pij}. At large string tension, the amplitude admits a systematic expansion around flat space, $A(S,T)=\sum_{k\ge0}(\alpha'/R^2)^k A^{(k)}(S,T)$, where $S,T,U$ are the Mandelstam variables in string units, $S+T+U=0$, $R$ is the common radius of AdS$_5$ and S$^5$, and $\sqrt{\lambda}=R^2/\alpha'$ with $\lambda$ the 't~Hooft coupling. The leading term is the flat-space Virasoro-Shapiro amplitude
\begin{equation}\label{eq:flatVS}
A^{(0)}(S,T)=\frac{1}{U^2}\int d^2z\,|z|^{-2S-2}|1-z|^{-2T-2}.
\end{equation}
Remarkably, curvature corrections can be incorporated by dressing the flat-space integrand in~\eqref{eq:flatVS} with single-valued multiple polylogarithms (SVMPLs) of total weight $3k$ at order $k$~\cite{Alday:2023jdk,Alday:2023mvu}. Recent pure-spinor world-sheet calculations motivate this deformation and derive it to all orders at leading transcendental weight~\cite{Alday:2026pij}. To fix such an ansatz, one demands that the coefficients of the poles of the amplitude be consistent with the OPE of the dual CFT, and with the scaling dimensions and OPE coefficients of the exchanged operators fixed at lower orders~\cite{Alday:2023mvu}. This suffices to fix $A^{(1)}$~\cite{Alday:2022xwz,Alday:2023jdk}, while fixing $A^{(2)}$ requires just four additional numbers from integrability~\cite{Alday:2023mvu}.

At third order, the amplitude probes how curvature lifts the degeneracy of string states with the same spin and flat-space mass. In particular, its residues involve the third moment of the leading energy shifts, weighted by the squared OPE coefficients. The first two curvature corrections determine only the first two moments, which in general do not fix the third. The QSC, however, gives us access to the individual energy shifts and thus to new constraints on these weighted sums.

In this Letter, we determine the full third curvature correction to the AdS Virasoro-Shapiro amplitude. The world-sheet bootstrap, the pure-spinor result~\cite{Alday:2026pij} and QSC spectral data alone leave it underdetermined, and we obtain two further constraints. First, at high energy and fixed scattering angle, we conjecture that the classical solution of~\cite{Alday:2023pzu} implies the absence of certain subleading terms, allowing us to predict the two leading high-energy terms of $A^{(3)}$ from $A^{(1)}$ and $A^{(2)}$. Second, for twist-two operators, we use integrability to determine the third curvature correction to the small-spin slope of the structure constants; combined with the classical string result~\cite{Basso:2025mca}, this constrains the residues of $A^{(3)}$ along the leading Regge trajectory.

Together, these constraints uniquely fix all 919 independent parameters of the world-sheet ansatz. Two checks against independent data confirm the result: we reproduce the two low-energy coefficients fixed independently by supersymmetric localisation, and find a new analytic value of the Konishi structure constant at order $\lambda^{-3/2}$, which agrees with the finite-coupling integrability calculation~\cite{Ekhammar:2026sli} to about nine significant digits. The spin-four structure constant likewise agrees with new finite-coupling data.
The amplitude then becomes a generating function for new string data. Its residues give, in closed form, the third curvature correction to the structure constants of every state on the leading Regge trajectory, for arbitrary spin~\eqref{eq:D222}, and its low-energy expansion gives new Wilson coefficients. It also determines the next stringy correction to the energy-energy correlator (EEC), showing how the uniform energy distribution of the strong-coupling limit develops angular structure (see \eqref{eq:EECcoeff}).


\section{Bootstrapping the AdS Virasoro-Shapiro amplitude}\label{sec:bootstrap}

The bootstrap constrains the world-sheet integrand by matching the poles of the amplitude to the spectrum and three-point couplings of the exchanged string states~\cite{Alday:2022uxp,Alday:2022xwz,Alday:2023jdk,Alday:2023mvu}. At order $k$ in curvature, the world-sheet ansatz takes the form $A^{(k)}=B^{(k)}(S,T)+B^{(k)}(U,T)+B^{(k)}(S,U)$,
\begin{equation}\label{eq:ansatz}
\begin{gathered}
B^{(k)}(S,T)=\int\! d^2z\,|z|^{-2S-2}|1-z|^{-2T-2}\,G^{(k)}(S,T,z).
\end{gathered}
\end{equation}
This modifies the flat-space integral~\eqref{eq:flatVS} by the insertion
\begin{equation}\label{eq:insertion}
G^{(k)}(S,T,z)=\frac{1}{U^2}\sum_w p_w(S,T)\,\cL_w(z),
\end{equation}
where the $\cL_w$ form a basis of SVMPLs of total weight $3k$~\cite{Brown:2013gia,SM}. The unknowns are the rational coefficients of homogeneous polynomials $p_w$ of degree $2k$.
The number of independent parameters is determined by
removing combinations that cancel in the sum over channels, and listed in Table~\ref{tab:ansatz}.

\begin{table}[tbp]
\caption{Size of the world-sheet ansatz for the first three curvature corrections~\cite{Alday:2023jdk,Alday:2023mvu,SM}.}
\label{tab:ansatz}
\begin{ruledtabular}
\begin{tabular}{lrrr}
Curvature order $k$ & 1 & 2 & 3\\
\hline
Transcendental weight & 3 & 6 & 9\\
Basis functions & 7 & 45 & 331\\
Rational coefficients & 11 & 115 & 1163\\
Redundant combinations & 2 & 17 & 244\\
\hline
Independent parameters & 9 & 98 & 919\\
\end{tabular}
\end{ruledtabular}
\end{table}

\paragraph*{Poles and OPE data.}
The $S$-channel poles of $B^{(k)}(S,T)$ arise from the region near $z=0$. Expanding the integrand there and performing the angular integral leaves terms of the form
\begin{equation}\label{eq:logpole}
\int_{|z|<1} d^2z\,|z|^{2\delta-2S-2}\log^m|z|^2
=-\frac{m!}{(S-\delta)^{m+1}}.
\end{equation}
Each power of the logarithm thus raises the pole order by one. The crossed terms in~\eqref{eq:ansatz} give analogous contributions. Since an SVMPL of weight $3k$ contains at most $3k$ powers of $\log|z|^2$ near the origin, $A^{(k)}$ has poles of order at most $3k+1$.

In flat space, factorisation fixes the residue at $S=\delta$ in terms of the three-point couplings of two gravitons to massive string states at level $\delta$. In AdS, the analogous information comes from the OPE of two stress-tensor multiplet primaries.

The exchanged string states are dual to single-trace operators of dimension $\Delta$ and spin $\ell\le 2\delta-2$. The conformal block expansion applied to $A(S,T)$ expresses the coefficients of the poles of $A(S,T)$ in terms of their twists $\tau=\Delta-\ell$ and OPE coefficients $C_{\tau,\ell}$. At strong coupling we write~\cite{Alday:2023mvu}
\begin{equation}\label{eq:strongOPE}
\begin{aligned}
\tau&=2\sqrt{\delta}\,\lambda^{1/4}-\ell-2
+\frac{\tau_2}{\lambda^{1/4}}+\frac{\tau_4}{\lambda^{3/4}}
+\frac{\tau_6}{\lambda^{5/4}}+\cdots,\\
C_{\tau,\ell}^2&=\mathcal N_{\tau,\ell}\left(f_0+\frac{f_1}{\lambda^{1/4}}
+\frac{f_2}{\lambda^{1/2}}+\cdots+\frac{f_6}{\lambda^{3/2}}+\cdots\right).
\end{aligned}
\end{equation}
The normalisation factor $\mathcal N_{\tau,\ell}$ is given in~\cite{SM}. Since the amplitude expands in powers of $1/\sqrt\lambda$, cancellation of odd powers of $\lambda^{-1/4}$ fixes $f_1,f_3,f_5$ in terms of lower-order data.

Curvature splits the energies of states that share the same flat-space mass and spin. The Borel-Mellin transform of the conformal block expansion expanded at large $\lambda$ produces higher-order poles whose coefficients involve sums over these states, denoted by $\avg{\cdots}_{\delta,\ell}$. For $A^{(3)}$, lower-order data fix all poles of orders five through ten. At each of the four remaining pole orders, one new average enters for each spin $\ell$,
\begin{equation}\label{eq:newavg}
\begin{aligned}
(S-\delta)^{-4}&:\quad \avg{f_0\tau_2^3}_{\delta,\ell},\\
(S-\delta)^{-3}&:\quad \avg{f_2\tau_2^2+2f_0\tau_2\tau_4}_{\delta,\ell},\\
(S-\delta)^{-2}&:\quad \avg{f_4\tau_2+f_2\tau_4+f_0\tau_6}_{\delta,\ell},\\
(S-\delta)^{-1}&:\quad \avg{f_6}_{\delta,\ell}.
\end{aligned}
\end{equation}
The first three averages weight the couplings by energy shifts. The simple pole gives access to the third curvature correction to the squared OPE coefficients.

On the leading Regge trajectory, $\ell=2\delta-2$, a single twist-two operator contributes at each level, starting with Konishi at $\delta=1$. Lower-order amplitudes then fix the first two averages in~\eqref{eq:newavg}. The third also requires $\tau_6$. The strong-coupling expansion of the scaling dimensions on the leading $\mathfrak{sl}(2)$ trajectory is known to this order for arbitrary twist $L$ and spin~\cite{Gromov:2014bva,Ekhammar:2024rfj}. Note that the integrability literature labels a multiplet by the spin $\bar S=\ell+2$ and dimension $\bar\Delta=\Delta+2$ of its $\mathfrak{sl}(2)$ highest-weight state, e.g.\ $\bar S=2$ and $\bar\Delta=4+O(\lambda)$ for Konishi; here $L=2$~\cite{SM}.

Away from this trajectory, degeneracies grow rapidly. In the scalar sector alone, there are two states at level two and 22 at level four~\cite{Alday:2023flc}.

\paragraph*{Matching the residues.}
We match the world-sheet and OPE predictions for every pole order through level $\delta=15$. Requiring agreement for all $T$ and for each zeta component yields several thousand linear equations. We supplement these with the known structure of the low-energy expansion at this order, i.e.\ the absence of a supergravity term~\cite{Alday:2023mvu}, and the world-sheet relation at leading transcendental weight~\cite{Alday:2026pij,SM}. Together, these conditions reduce the number of independent parameters from 919 to 72.

\section{Integrability and new constraints}\label{sec:inputs}

When several string states share the same flat-space mass and spin, the four-point function probes their energy shifts only through weighted sums. At second order, integrability was needed only on the leading Regge trajectory, where a single state contributes at each level~\cite{Alday:2023mvu}. At third order, the spectrum along this trajectory still leaves 72 parameters free. We now need integrability to resolve the individual energy shifts on subleading trajectories.

\paragraph*{Resolving degeneracies.}
The fourth-order pole in~\eqref{eq:newavg} probes the cubic moment of the energy shifts. The flat-space amplitude and its first two curvature corrections determine the moments only up to quadratic order: $\avg{f_0}$, $\avg{f_0\tau_2}$ and $\avg{f_0\tau_2^2}$. At fixed level and spin, the QSC supplies the individual shifts $\tau_2$~\cite{Gromov:2023hzc}. If at most three distinct shifts contribute, these moments form a Vandermonde system for the total OPE weight at each shift. Solving it determines the cubic moment entering the fourth-order pole. Using the known weights~\cite{Julius:2023hre}, we obtain
\begin{equation}\label{eq:cubicMoments}
\delta^{3/2}\avg{f_0\tau_2^3}_{\delta,\ell}=
\begin{cases}
128 & (\delta,\ell)=(2,0),\\
294427/512 & (\delta,\ell)=(3,0),\\
1787049/1024 & (\delta,\ell)=(3,2).
\end{cases}
\end{equation}
On the second Regge trajectory, $\ell=2\delta-4$, we have four distinct shifts for $\delta\ge4$ but only three known moments. We assume that the family through states~3 and~196 has vanishing flat-space weight, as the known moments and QSC shifts imply at $(\delta,\ell)=(2,0)$ and $(3,2)$, respectively. This leaves three shifts in the Vandermonde system. Guided by the numerical QSC data of~\cite{Julius:2024ewf}, we conjecture a simple form for one OPE weight and for the sum of the shifts of the two parity pairs. Together with the lower-order moments, these assumptions give the cubic moment at each level~\cite{SM}. At $\delta=4$ we find
\begin{equation}\label{eq:cubicInput}
\left.\delta^{3/2}\avg{f_0\tau_2^3}_{\delta,\ell}\right|_{(\delta,\ell)=(4,4)}
=\frac{26617655}{3888}.
\end{equation}
We impose the resulting cubic moments at $\delta=4,5,6$~\cite{SM}.

The third-order pole probes the next energy shifts $\tau_4$. For the level-two scalars the known spectrum fixes the rational part of the second average in~\eqref{eq:newavg}. At level three we determined the missing shifts by continuing the QSC solutions to strong coupling and fitting the resulting energies. For the two scalars that couple in flat space we find $3\sqrt{3}\,\tau_4=-31-81\z_3$ for state~83 and $3\sqrt{3}\,\tau_4=-259-81\z_3$ for state~84, where states are labelled by their IDs in the QSC database of~\cite{Gromov:2023hzc}. The fits support these expressions to nine and eight digits, respectively. We also impose the analogous QSC data for $\tau_6$ of the level-two scalars and for $\tau_4$ of the level-three spin-two states, although the final solution does not need them~\cite{SM}. We do not assume that states whose flat-space OPE coefficient vanishes decouple at higher orders. The full spectral data are given in~\cite{SM}.

\paragraph*{Structure constants on the leading Regge trajectory.}
It remains to determine $f_6$ on the leading Regge trajectory. Following~\cite{Basso:2025mca}, we assume that the logarithm of the structure constant of the twist-two operators, stripped of a known kinematic factor, is polynomial in the spin order by order in $1/\sqrt{\lambda}$. For the series in~\eqref{eq:strongOPE} this implies
\begin{equation}\label{eq:fPoly}
\log\sum_{k\ge0}\frac{f_k}{\lambda^{k/4}}\Big|_{\lambda^{-3/2}}=\kappa(\ell+2)+2\sum_{j=1}^{4}d_j (\ell+2)^j ,
\end{equation}
where $\kappa(\ell+2)$ is an explicit Laurent polynomial with powers $(\ell+2)^{-3},\dots,(\ell+2)^4$, given in~\cite{SM}.
The classical string fixes $d_4$~\cite{Basso:2025mca}. We compute $d_1$ numerically from the asymptotic Bethe ansatz and the first L\"uscher correction, assuming that higher wrapping corrections start at $O((\ell+2)^2)$.\footnote{At order $\lambda^{-2}$, our numerical calculation predicts the corresponding linear coefficient $\frac{1}{256}(-933+420\z_3+840\z_5)$.}
We find
\begin{equation}\label{eq:spinSlope}
\begin{aligned}
d_1&=-\frac{29}{16}+\frac38\z_3,\\
d_4&=-\frac{595}{1024}+\frac{29}{128}\z_3+\frac{9}{32}\z_5+\frac{45}{256}\z_7.
\end{aligned}
\end{equation}
With $d_1$ and $d_4$ as inputs, the bootstrap fixes $d_2$ and $d_3$.

\paragraph*{Transcendentality of the OPE data.}
We assume that the zeta values entering each average in~\eqref{eq:newavg} follow the pattern observed at lower orders, i.e.\ that they are rational combinations of single-valued multiple zeta's up to weight 0, 3, 6 and 9~\cite{SM}. We further conjecture that certain odd-zeta contributions are universal at fixed string level~\cite{SM}. We impose only the resulting relation for the third-order pole,
\begin{equation}\label{eq:zetaMoment}
\begin{aligned}
&\avg{f_2\tau_2^2+2f_0\tau_2\tau_4}\big|_{\z_3}
=2\delta^2\avg{f_0\tau_2^2}-6\delta^{3/2}\avg{f_0\tau_2}.
\end{aligned}
\end{equation}
Both moments on the right are known from lower orders.

\paragraph*{High-energy scattering.}
At large $S$ and fixed $T/S$, we expect that on the high energy saddle $z=z_0 \equiv \frac{S}{S+T}$ we have $A(S,T) \sim A^{(0)} e^{-\mathcal{S}}$ with the classical action~\cite{Alday:2023pzu}
\begin{equation}
-\mathcal{S} = \frac{S^2}{R^2} V_3(z_0) +  \frac{S^3}{R^4} V_5(z_0)+  \frac{S^4}{R^6} V_7(z_0)+\ldots
\end{equation}
This implies that $\log(A/A^{0}) |_{R^{-2k}} = O(S^{1+k})$ on the saddle. While this is implied for $A^{(1)}$ and $A^{(2)}$ by exponentiation of the leading term, for $A^{(3)}$ it gives the additional contraint
\begin{equation}\label{eq:highEnergy}
a_3-a_1a_2+\tfrac13 a_1^3=O(S^4),
\qquad a_k=\frac{A^{(k)}}{A^{(0)}}.
\end{equation}

\paragraph*{The solution.}
Taken together, these constraints fix all 919 independent coefficients of the amplitude uniquely (Table~\ref{tab:stages}). The full world-sheet integrand is displayed in~\cite{SM}. The ancillary files contain the integrand and the OPE averages in~\eqref{eq:newavg} through level 15~\cite{SM}.

\begin{table}[t]
\caption{Number of free parameters after each stage of the bootstrap through string level $\delta=15$.}
\label{tab:stages}
\begin{ruledtabular}
\begin{tabular}{lc}
Cumulative constraints & Free\\
\hline
Independent terms in the ansatz & 919\\
Residues, low energy and world-sheet relation & 72\\
QSC spectrum, $d_1$, $d_4$, transcendentality, high energy & 3\\
Second trajectory, cubic moments at $\delta=4,5,6$ & 0\\
\end{tabular}
\end{ruledtabular}
\end{table}

\section{Results and independent checks}\label{sec:results}

\paragraph*{The leading Regge trajectory.}
From the residues of the amplitude we can extract the structure constant of twist-two operators at any even spin $\ell$. Imposing a quartic dependence on spin at $\ell=0,2,4,6$, with the linear and quartic coefficients fixed by~\eqref{eq:spinSlope}, we obtain, with $\bar S=\ell+2$,
\begin{align}
\sum_{j=1}^{4} d_j \bar S^j={}&\big(\tfrac38\z_3-\tfrac{29}{16}\big)\bar S+\big(\tfrac{131}{768}+\tfrac{27}{32}\z_3+\tfrac34\z_5\big)\bar S^2\nonumber\\[-8pt]
&+\big(\tfrac{991}{768}-\tfrac{15}{32}\z_3+\tfrac34\z_5+\tfrac34\z_3^2\big)\bar S^3\label{eq:D222}\\
&+\big(\tfrac{29}{128}\z_3+\tfrac{9}{32}\z_5+\tfrac{45}{256}\z_7-\tfrac{595}{1024}\big)\bar S^4.\nonumber
\end{align}
The quadratic and cubic coefficients are new outputs of our procedure. We have verified that the same polynomial exactly reproduces the results extracted from the amplitude for $\ell=8,10,\ldots,28$. The OPE data for the $\ell=2$ and $\ell=4$ operators are given in~\cite{SM}.

\paragraph*{The Konishi structure constant.}
For the Konishi operator, we find
\begin{equation}\label{eq:f6}
\begin{aligned}
f_6{}={}&-\tfrac{6291615}{65536}-\tfrac{162253}{1024}\z_3+\tfrac{129}{32}\z_5+\tfrac{245}{16}\z_3^2\\
&+\tfrac{45}{8}\z_7-6\z_3\z_5+\tfrac43\z_3^3.
\end{aligned}
\end{equation}
To compare with the finite-coupling computation of~\cite{Ekhammar:2026sli}, we express our result in terms of the structure constant $\widehat C_p$ of the spin-2 Konishi descendant with two half-BPS operators of dimension $p$. Combining our result at $p=2$ from~\eqref{eq:f6} with the known $p$-dependence~\cite{Basso:2025mca,Ekhammar:2026sli}, we obtain
\begin{equation}\label{eq:Chat}
\begin{aligned}
{}&\log\widehat C_p^{\,2}=\frac{\frac54+2\z_3}{\sqrt\lambda}+\frac{\frac1{32}-(3+2p^2)\z_3-3\z_5}{\lambda}
+\frac{1}{\lambda^\frac32}\Big[\tfrac{45}{8}\z_7\\
&+12\z_3^2+\big(36+\tfrac{3p^2}{2}\big)\z_5+\big(\tfrac{67}{4}+p^2\big)\z_3-\tfrac{703}{192} \Big]+O(\lambda^{-2}).
\end{aligned}
\end{equation}
The $\z_3^3$ and $\z_3\z_5$ terms in $f_6$ cancel in $\log\widehat C_p^{\,2}$, as expected from the weight bound of~\cite{Basso:2025mca}.

An independent analysis of the finite-coupling data of~\cite{Ekhammar:2026sli} gives $87.84344238\pm6\times10^{-8}$ for the coefficient of $\lambda^{-3/2}$ in $\log\widehat C_2^{\,2}$~\cite{SM}, in excellent agreement with our analytic prediction of $87.8434423897$. For the spin-four operator, new finite-coupling data give $232.61(2)$ for the $\lambda^{-3/2}$ coefficient of the logarithm of its reduced structure constant~\cite{SM}, against $232.6083$ from~\eqref{eq:D222}.

\paragraph*{Low-energy expansion and localisation.}
We define the Wilson coefficients by $A^{(k)}\supset 2\alpha^{(k)}_{a,b}\hs_2^a\hs_3^b$, where $\hs_2=\frac12(S^2+T^2+U^2)$ and $\hs_3=STU$~\cite{SM}. Expanding $A^{(3)}$ at low energies, we obtain
\begin{equation}\label{eq:loc}
\alpha^{(3)}_{0,0}=-\tfrac{1120}{9}\z_3^2,\qquad
\alpha^{(3)}_{1,0}=-\tfrac{17749}{3}\z_3\z_5,
\end{equation}
in exact agreement with supersymmetric localisation~\cite{Binder:2019jwn,Chester:2020dja,Alday:2023mvu}. These coefficients probe the OPE data of all string levels and spins~\cite{Alday:2022uxp}.

Our solution determines all $\alpha^{(3)}_{a,b}$~\cite{SM}. In particular, we find
\begin{equation}\label{eq:alpha01}
\alpha^{(3)}_{0,1}=-\tfrac{10313765}{288}\z_9-\tfrac{54710}{9}\z_3^3 .
\end{equation}
At order $\lambda^{-9/2}$ the Mellin amplitude encodes the $D^{12}R^4$ interaction, with twelve covariant derivatives acting on four Riemann tensors, and its curvature corrections. We define $\sigma_2=s_1^2+s_2^2+s_3^2$ and $\sigma_3=s_1s_2s_3$, where the Mellin variables satisfy $s_1+s_2+s_3=0$~\cite{SM}. The lower-order amplitudes $A^{(0)},A^{(1)},A^{(2)}$ fix the terms of degree four and higher in the Mellin variables~\cite{Alday:2023mvu}. The coefficient~\eqref{eq:alpha01} fixes the term proportional to $\sigma_3$. The two localisation constraints then determine the coefficient of $\sigma_2$ and the constant term. Combining these results, we obtain
\begin{align}
&M\big|_{\lambda^{-9/2}}=\z_9\big(\tfrac{155925}{2}\sigma_2^3+207900\sigma_3^2-\tfrac{14119875}{2}\sigma_2\sigma_3\nonumber\\
&+\tfrac{36027915}{4}\sigma_2^2-\tfrac{360981775}{2}\sigma_3+\tfrac{12702860555}{96}\sigma_2\label{eq:M92}\\
&+\tfrac{207024885265}{864}\big)+\z_3^3\big(415800\sigma_3^2-1197000\sigma_2\sigma_3\nonumber\\
&+1146180\sigma_2^2-30637600\sigma_3+\tfrac{58610720}{3}\sigma_2+\tfrac{1009999360}{27}\big).\nonumber
\end{align}
This completes the calculation of the $D^{12}R^4$ correction to the Mellin amplitude. From the $\sigma_2$ and constant terms we also read off two Wilson coefficients at higher orders in the curvature expansion,
\begin{equation}
\begin{aligned}
\alpha^{(4)}_{1,0}&=\tfrac{362938873}{1728}\z_9+\tfrac{837296}{27}\z_3^3,\\
\alpha^{(6)}_{0,0}&=\tfrac{41404977053}{20736}\z_9+\tfrac{25249984}{81}\z_3^3.
\end{aligned}
\end{equation}

\paragraph*{Subleading Regge trajectories.}
For the last two averages in~\eqref{eq:newavg}, the solution satisfies zeta relations similar to~\eqref{eq:zetaMoment}, even though we imposed them only for the third-order pole, see~\cite{SM}.

At $(\delta,\ell)=(2,0)$, the third average in~\eqref{eq:newavg} separates the contributions of two states to $\avg{f_4}$. Combining it with the QSC value of $\tau_6$ for state~4 gives $f_4=5/16$ for state~3, even though $f_0=f_2=0$ for this state~\cite{SM}. At $(\delta,\ell)=(3,2)$, the QSC shifts of the spin-two states instead give $f_2=0$ for state~196, which also has $f_0=0$. We did not assume this. The OPE data for the degenerate levels are given in~\cite{SM}.

\paragraph*{Energy-energy correlator.}
Following the detector transform of~\cite{Belitsky:2013ofa,Goncalves:2014ffa,Ren:2026zxs} and using the same integration procedure as in~\cite{Jackson:2026eml}, we obtain the next term of the planar EEC in the state created by a stress-tensor multiplet primary. With $\xi=(1-\cos\theta)/2$ and the supergravity contribution normalised to one, we find $\mathrm{EEC}_2|_{\lambda^{-5/2}}=\lambda^{-5/2}\sum_{n=0}^{3}c_{3,3-n}Q_{n,2}(\xi)$, with the angular functions $Q_{n,2}$ of~\cite{Goncalves:2014ffa} and the coefficients
\begin{align}
c_{3,0}={}&3780\z_5+1260\z_2\z_3,\nonumber\\
c_{3,1}={}&720\z_2-1440\z_3+1530\z_4-28440\z_5-10800\z_2\z_3,\nonumber\\
c_{3,2}={}&-\tfrac{11480}{3}\z_2+\tfrac{22120}{3}\z_3-6880\z_4+\tfrac{233810}{3}\z_5\nonumber\\
&+32780\z_2\z_3-\tfrac{1765}{6}\z_6+220\z_3^2,\nonumber\\
c_{3,3}={}&\tfrac{83236}{15}\z_2-\tfrac{29884}{3}\z_3+8205\z_4-\tfrac{230708}{3}\z_5\nonumber\\
&-\tfrac{174412}{5}\z_2\z_3+\tfrac{1297}{2}\z_6-510\z_3^2-\tfrac{388}{15}\z_8\nonumber\\
&+48\z_3\z_5-\tfrac{72}{5}\z_2\z_3^2-\tfrac{112}{5}\z_{5,3},\label{eq:EECcoeff}
\end{align}
At this order, constants of transcendental weight eight survive
the detector transform. They occur exclusively in $c_{3,3}$ and
therefore multiply $Q_{0,2}(\xi)$; in particular, the depth-two
multiple zeta value $\z_{5,3}=\sum_{m>n\ge1}m^{-5}n^{-3}$ remains in the final result.
\section{Discussion and outlook}\label{sec:discussion}

At third order, the world-sheet bootstrap of string amplitudes in AdS requires spectral data for individual states away from the leading Regge trajectory and several additional assumptions. However, the fact that the localisation check tests all spectral input and the successful comparisons with the finite-coupling structure constants at spins two and four support confidence in the result.

Two immediate goals to substantiate the assumptions further are to derive the subleading high-energy constraint from the world-sheet~\cite{Alday:2026pij,Alday:2026xfe}. At higher orders, the example of state~3 shows that one must allow states with vanishing flat-space couplings to enter.
The high-energy constraint and the zeta-value rules turned out to be unexpectedly constraining, which makes the next order a realistic target. As a by-product, the amplitude yields new OPE data away from the leading Regge trajectory~\cite{SM}, a natural testing ground for finite-coupling integrability computations of structure constants~\cite{Ekhammar:2026sli}.
The amplitude also gives access to the next curvature corrections in the Regge limit~\cite{Alday:2024xpq} and to the strong-coupling expansion of EECs~\cite{Dempsey:2025yiv,Ren:2026zxs,Jackson:2026eml}.

We expect that extending the world-sheet bootstrap program to the third curvature correction in other backgrounds~\cite{Chester:2024esn,Alday:2024yax,Chester:2024wnb} requires at least a similar amount of inputs, giving ample motivation for the integrability program to push for further progress also in these theories.

\begin{acknowledgments}
We thank  Luis F. Alday, Vito Pellizzani and Aur\'elie Str\"omholm Sangar\'e for discussions on related topics. A.G. is supported by a Royal Society grant URF$\backslash$R1$\backslash$241371. T.H. is supported by the STFC grant ST/X000591/1. The work of N.G. was supported by the Science and Technology Facilities Council (STFC) under the grant ST/X000753/1.
AI tools (GPT Astra~6.2 and~6.3, GPT Sol~6.2, Claude Fable~5.2 and Claude Opus~5.5) were used in preparing this work. Some of the symbolic and numerical verifications were performed in Mathematica through the Wolfbook interface~\cite{Wolfbook}, which records the computations of both the authors and the AI in shared notebooks, so that each step can be inspected. Fast exact symbolic computations were performed with WolfSym~\cite{WolfSym}. The authors take full responsibility for the content of the paper.
\end{acknowledgments}

\bibliography{refs}

\clearpage
\onecolumngrid
\begin{center}
{\large\bfseries Supplemental Material}
\end{center}
\setcounter{section}{0}
\setcounter{equation}{0}
\setcounter{table}{0}
\setcounter{figure}{0}
\setcounter{secnumdepth}{2}
\renewcommand{\thesection}{S\arabic{section}}
\renewcommand{\thesubsection}{\thesection.\arabic{subsection}}
\renewcommand{\theequation}{S\arabic{equation}}
\renewcommand{\thetable}{S\arabic{table}}
\renewcommand{\thefigure}{S\arabic{figure}}
\makeatletter
\renewcommand{\p@subsection}{}
\makeatother
\input{supplemental_body}

\end{document}

%% file: supplemental_body.tex
\renewcommand{\theHequation}{supplement.\arabic{equation}}

This Supplemental Material contains the conventions (Sec.~\ref{sec:conv}), the ansatz and the world-sheet relation (Sec.~\ref{sec:ansatz}), the spectral input (Sec.~\ref{sec:sum}), the spectral and conjectural inputs (Sec.~\ref{sec:SMinputs}), the minimal set of conditions (Sec.~\ref{sec:minimal}), OPE data and low energy coefficients (Sec.~\ref{sec:SMresults}), the full world-sheet integrand (Sec.~\ref{sec:G3}) and finite-coupling data for spin four (Sec.~\ref{sec:spinFourData}). Equation numbers without ``S'' refer to the Letter.

\section{Conventions}\label{sec:conv}

We follow~\cite{Alday:2022uxp,Alday:2023mvu}. The reduced correlator $\mathcal T(U,V)$ of four $\cO_2$ has the Mellin representation
\begin{equation}
\mathcal T(U,V)=\int\frac{ds_1ds_2}{(4\pi i)^2}\,U^{\frac{s_1}2+\frac23}V^{\frac{s_2}2-\frac43}\,
\Gamma\big(\tfrac43-\tfrac{s_1}2\big)^2\Gamma\big(\tfrac43-\tfrac{s_2}2\big)^2\Gamma\big(\tfrac43-\tfrac{s_3}2\big)^2M(s_1,s_2),\qquad s_1+s_2+s_3=0,
\end{equation}
at leading order in $1/N^2$. With $\sigma_2=s_1^2+s_2^2+s_3^2$ and $\sigma_3=s_1s_2s_3$,
\begin{equation}\label{eq:M}
M=\frac{8}{(s_1-\frac23)(s_2-\frac23)(s_3-\frac23)}+\sum_{a,b\ge0}\frac{\Gamma(2a+3b+6)}{8^{a+b}\lambda^{\frac32+a+\frac32b}}\,\sigma_2^a\sigma_3^b
\Big(\alpha^{(0)}_{a,b}+\frac{\alpha^{(1)}_{a,b}}{\sqrt\lambda}+\frac{\alpha^{(2)}_{a,b}}{\lambda}+\frac{\alpha^{(3)}_{a,b}}{\lambda^{3/2}}+\dots\Big).
\end{equation}
The amplitude is the Borel transform
\begin{equation}\label{eq:borel}
A(S,T)=2\lambda^{3/2}\int_{a-i\infty}^{a+i\infty}\frac{d\alpha}{2\pi i}\,e^{\alpha}\alpha^{-6}\,M\Big(\frac{2\sqrt\lambda S}{\alpha},\frac{2\sqrt\lambda T}{\alpha}\Big)=\sum_{k\ge0}\lambda^{-k/2}A^{(k)}(S,T),
\end{equation}
so that $A^{(k)}$ is the supergravity term [$1/\hs_3$, $-\frac23\hs_2/\hs_3^2$, $\frac29\hs_2^2/\hs_3^3$ for $k=0,1,2$, and zero for $k>2$] plus $2\sum_{a,b}\alpha^{(k)}_{a,b}\hs_2^a\hs_3^b$, with $\hs_2=\frac12(S^2+T^2+U^2)$ and $\hs_3=STU$. In the pure-spinor description this combination of a Mellin and a Borel transform arises from the integral over the centre-of-mass position of the string~\cite{Alday:2026pij}.

An exchanged long multiplet at string level $\delta$ has spin $\ell$, twist $\tau$ and squared OPE coefficient
\begin{align}
\tau&=2\sqrt\delta\,\lambda^{1/4}-\ell-2+\tau_2\lambda^{-1/4}+\tau_4\lambda^{-3/4}+\tau_6\lambda^{-5/4}+\dots,\\
C^2_{\tau,\ell}&=\frac{\pi^3}{2^{12}}\frac{2^{-2\tau}\tau^6}{\sin^2(\pi\tau/2)}\frac{1}{2^{2\ell}(\ell+1)}\Big(f_0+f_1\lambda^{-1/4}+f_2\lambda^{-1/2}+\dots\Big).\label{eq:C2}
\end{align}
The prefactor multiplying the series in parentheses is $\mathcal N_{\tau,\ell}$ in~\eqref{eq:strongOPE} of the Letter. The odd coefficients $\tau_3=\tau_5=0$ and $f_1,f_3,f_5$ are fixed by the cancellation of odd powers of $\lambda^{-1/4}$ in $A$. Averages $\avg{\cdots}_{\delta,\ell}$ are sums over all operators with the same $(\delta,\ell)$. Individual states carry the numbers of the QSC database of~\cite{Gromov:2023hzc}.

\section{Ansatz and world-sheet relation}\label{sec:ansatz}

We construct the basis in~\eqref{eq:insertion} of the Letter from SVMPLs in the alphabet $\{0,1\}$. The functions entering $G^{(k)}$ are $\cL_w(z)\pm\cL_w(1-z)+\cL_w(\bar z)\pm\cL_w(1-\bar z)$, times symmetric (for $+$) or antisymmetric (for $-$) polynomials $p_w(S,T)$ of degree $2k$, so that $B^{(k)}(S,T)=B^{(k)}(T,S)$. ``Weight $3k$'' means an SVMPL of weight $3k$, or a product of single-valued zeta values and an SVMPL of lower weight, with total weight $3k$. The counts are:
\begin{center}
\begin{tabular}{@{}cccccc@{}}
\toprule
$k$ & weight & functions (sym, antisym) & coefficients per function & parameters & ambiguities\\
\midrule
1 & 3 & 4,\ 3 & 2,\ 1 & 11 & 2\\
2 & 6 & 25,\ 20 & 3,\ 2 & 115 & 17\\
3 & 9 & 170,\ 161 & 4,\ 3 & 1163 & 244\\
\bottomrule
\end{tabular}
\end{center}
The $k=1,2$ entries are from~\cite{Alday:2023jdk,Alday:2023mvu}. An ambiguity is a combination of parameters that changes $G^{(k)}$ but not $A^{(k)}$.

\paragraph*{World-sheet relation.} It was shown in~\cite{Alday:2026pij} from a world-sheet string theory computation that the leading transcendental part of the world-sheet integrand is given to all orders by
\begin{align}\label{eq:wsrel}
{}&U^2G^{(k)}(S,T;z)+S^2G^{(k)}(U,T;\tfrac1z)+T^2G^{(k)}(S,U;\tfrac{z}{z-1})\\
&=\frac{1}{k!}\Big(S^2\big[\cL_{000}-\tfrac12(\cL_{001}+\cL_{100})\big]+T^2\big[\cL_{111}-\tfrac12(\cL_{011}+\cL_{110})\big]+SU\cL_{010}+TU\cL_{101}+2S^2\z_3\Big)^{k}+\text{lower weight}.\nonumber
\end{align}
At $k=3$ this gives 317 independent linear conditions.

\section{World-sheet bootstrap at third order}\label{sec:sum}

$A^{(k)}$ has poles at $S=\delta$ of order up to $3k+1$. The residue of $(S-\delta)^{-j}$ is $\delta^{\,j-3-k}$ times a sum over $\ell$ of polynomials of degree $\ell$ in $T/\delta$. These polynomials are independent of $\delta$ and linear in averages of the OPE data. The derivation (Mack polynomials, Borel transform, saddle point over descendants with $m\sim\sqrt\lambda$) follows~\cite{Alday:2022uxp,Alday:2022xwz,Fardelli:2023fyq}.
The new averages entering at each order are:
\begin{center}
\begin{tabular}{@{}lll@{}}
\toprule
order & amplitude & new averages, with the pole order $j$ where each first appears\\
\midrule
$\lambda^{0}$ & $A^{(0)}$ & $\avg{f_0}$ ($j=1$)\\
$\lambda^{-1/2}$ & $A^{(1)}$ & $\avg{f_0\tau_2}$ ($j=2$), $\avg{f_2}$ ($j=1$)\\
$\lambda^{-1}$ & $A^{(2)}$ & $\avg{f_0\tau_2^2}$ ($j=3$), $\avg{f_0\tau_4+f_2\tau_2}$ ($j=2$), $\avg{f_4}$ ($j=1$)\\
$\lambda^{-3/2}$ & $A^{(3)}$ & the four averages of~\eqref{eq:newavg}, at $j=4,3,2,1$\\
\bottomrule
\end{tabular}
\end{center}
At $\lambda^{-3/2}$ the residues with $j=5,\dots,10$ contain only lower-order data.

\paragraph*{Low-energy conditions.} $A^{(3)}$ has no supergravity term, so we impose that there are no terms of negative degree. After this, the low energy expansion contains only non-negative powers of $\hs_2$ and $\hs_3$.

\paragraph*{Zeta content.} For the four averages in~\eqref{eq:newavg} of the Letter we use the following assumption. Multiplied by $\delta^{3/2}$, $\delta^2$, $\delta^{5/2}$ and $\delta^3$ respectively, they are assumed to be rational combinations of $\{1\}$, $\{1,\z_3\}$, $\{1,\z_3,\z_5,\z_3^2\}$ and $\{1,\z_3,\z_5,\z_3^2,\z_7,\z_3\z_5,\z_9,\z_3^3\}$, extending the pattern of the lower orders.

\paragraph*{Leading trajectory.}
For the leading $\mathfrak{sl}(2)$ trajectory (mode number $n=1$), the strong-coupling expansion at arbitrary fixed twist $L$ and spin $\bar S$ takes the form~\cite[Sec.~5.3]{Ekhammar:2024rfj}
\begin{equation}\label{eq:leadingSpectrum}
\begin{aligned}
\bar\Delta^2={}&L^2+\bar S\left(2\sqrt\lambda-1+
\frac{L^2-\tfrac14}{\sqrt\lambda}+\frac{L^2-\tfrac14}{\lambda}\right)\\
&+\bar S^2\left(\frac32+\frac{\tfrac38-3\z_3}{\sqrt\lambda}
+\frac{\tfrac5{16}-\tfrac12 L^2-\tfrac92\z_3}{\lambda}\right)\\
&+\bar S^3\left(-\frac{3}{8\sqrt\lambda}+\frac{3(20\z_3+20\z_5-3)}{16\lambda}\right)
+\frac{31\bar S^4}{64\lambda}+O(\lambda^{-3/2}),
\end{aligned}
\end{equation}
where $\bar\Delta=\Delta+2$ and $\Delta$ is the scaling dimension of the superconformal primary, and $\bar S=\ell+2$ is the spin of the $\mathfrak{sl}(2)$ highest-weight state of the same multiplet. For the twist-two states exchanged here, $L=2$, $\ell=2\delta-2$ and $\bar\Delta=\tau+\ell+2$. Expanding the positive square root through order $\lambda^{-5/4}$ gives $\tau_6$ in~\eqref{eq:strongOPE}. Together with the lower-order amplitudes this fixes the first three averages in~\eqref{eq:newavg} on the leading trajectory.

\section{Inputs}\label{sec:SMinputs}

\paragraph*{Spectral data.} We use the following spectral data at $\delta\le3$ (identification of~\cite{Julius:2023hre}):
\begin{center}\small
\renewcommand{\arraystretch}{1.3}
\begin{tabular}{@{}cclcccl@{}}
\toprule
state & $(\delta,\ell)$ & $f_0$ & $\tau_2$ & $\tau_4$ & $\tau_6$ & status / use\\
\midrule
1 & $(1,0)$ & $1$ & $2$ & $\frac12-3\z_3$ & $\frac12+6\z_3+\frac{15}2\z_5$ & Konishi, known~\cite{Gromov:2014bva,Ekhammar:2024rfj}\\
3 & $(2,0)$ & $0$ & $\sqrt2$ & -- & -- & $f_4=\frac5{16}$ output\\
4 & $(2,0)$ & $\frac14$ & $4\sqrt2$ & $-\frac{75+48\z_3}{4\sqrt2}$ & $\frac{509+264\z_3+240\z_5}{4\sqrt2}$ & $\tau_6$: QSC fit, 13 digits (check)\\
83 & $(3,0)$ & $\frac{25}{1024}$ & $\frac{11}{\sqrt3}$ & $-\frac{31+81\z_3}{3\sqrt3}$ & -- & QSC fit, 9 digits\\
84 & $(3,0)$ & $\frac{81}{1024}$ & $\frac{19}{\sqrt3}$ & $-\frac{259+81\z_3}{3\sqrt3}$ & -- & QSC fit, 8 digits\\
196 & $(3,2)$ & $0$ & $\frac{8}{\sqrt3}$ & -- & -- & $f_2=0$ output\\
197 & $(3,2)$ & $\frac{243}{1024}$ & $\frac{17}{\sqrt3}$ & $-\frac{196+81\z_3}{3\sqrt3}$ & -- & QSC fit, 12 digits\\
198, 199 & $(3,2)$ & $\frac{135}{1024}$ each & $\frac{13}{\sqrt3}$ & $-\frac{82+81\z_3}{3\sqrt3}$ & -- & parity pair; QSC fit, 5 digits\\
\bottomrule
\end{tabular}
\end{center}
We fit the strong-coupling expansion of the twist to numerical QSC data, varying the fit window and truncation order. Using the density formulation of~\cite{Ekhammar:2024rfj}, we reach $g=\sqrt\lambda/(4\pi)=20$ for state 4, $g=10$ for states 83, 84 and 197, and $g=3.9$ for the type~II state 198.
For the four $\delta=3$ states 83, 84, 197 and 198, fixing $\tau_0$ and $\tau_2$ gives
\[
3\sqrt3\,\tau_4+81\z_3\simeq -31,\,-259,\,-196,\,-82,
\]
respectively. For state 198, the least precise case, fits with $g\ge1$ give $-81.99994$ and $-81.99996$ at 18 and 20 terms.
For state 4, fixing also $\tau_4$, we find $4\sqrt2\,\tau_6\simeq1075.205683668533$. An integer-relation search on $\{1,\z_3,\z_5\}$ returns $509+264\z_3+240\z_5$ at 10 through 13 digits. We regard the fitted expressions in the table as numerical conjectures.

States 198 and 199 are related by parity and count as one effective state. From $f_0$ and $\tau_2$: $\delta^{3/2}\avg{f_0\tau_2^3}=128$, $\frac{294427}{512}$ and $\frac{1787049}{1024}$ at $(2,0)$, $(3,0)$ and $(3,2)$. The rational part of $\delta^2\avg{f_2\tau_2^2+2f_0\tau_2\tau_4}_{2,0}=-\frac{687}{2}+160\z_3$ follows because the lower orders force $f_2=0$ for state 3. At $(3,2)$ the corresponding average depends linearly on $f_2$ of state 196, which we leave free. The solution gives $f_2=0$ for state~196.

\paragraph*{Twist-two structure constants at small spin.} 
The reduced structure constant $\mathcal D_{222}$ is defined in~\cite{Basso:2025mca}, with argument $\ell+2$. Its relation to $C^2_{\tau,\ell}$ of~\eqref{eq:C2} uses the rescaling of~\cite{Caron-Huot:2024tzr}. On the leading trajectory, with $\bar\Delta=\tau+\ell+2$,
\begin{equation}\label{eq:Dmap}
\mathcal D_{222}^2=\mathcal R\,\frac{C^2_{\tau,\ell}}{\mathsf C^{2}_{\rm free}}\,\frac{2^8}{(\bar\Delta+\ell+4)^2}\,\frac{\sin^2(\frac{\pi\tau}2)}{[\frac\pi2(\tau-2)]^2}\,\frac{2^{3\ell}(\ell+1)\Gamma(\frac\ell2+1)^2}{(\ell+2)^\ell},
\end{equation}
where
\begin{align}
\mathcal R&=\Big(\frac{\sqrt\lambda\,(\ell+2)}{2}\Big)^{\ell+2}\frac{\bar\Delta\,\tau}{(\bar\Delta+\ell+2)^2}\,
\frac{\Gamma\big(\frac{\bar\Delta+\ell+3}2\big)\Gamma\big(\frac\tau2\big)^3}{\Gamma\big(\frac{\tau+1}2\big)\Gamma\big(\frac{\bar\Delta+\ell+2}2\big)^3},\\
\mathsf C^{2}_{\rm free}&=2(\tau+\ell+2)(\ell+1)\frac{\Gamma(\frac\tau2+1)^2\Gamma(\frac\tau2+\ell+2)^2}{\Gamma(\tau+1)\Gamma(\tau+2\ell+3)}.
\end{align}
Inserting~\eqref{eq:C2} and the twist that follows from~\eqref{eq:leadingSpectrum}, and expanding the logarithm at large $\lambda$, the coefficient of $\lambda^{-3/2}$ gives~\eqref{eq:fPoly} of the Letter with $\kappa(\ell+2)$, where
\begin{equation}\label{eq:kappa}
\begin{aligned}
\kappa(\bar S)={}&\tfrac{5779}{13440}\bar S^4-\tfrac{213}{320}\bar S^3-\tfrac{259}{160}\bar S^2+\tfrac{261}{64}\bar S-\tfrac{5833}{2880}
+\tfrac{239}{60\bar S}+\tfrac{6619}{1260\bar S^2}-\tfrac{293}{48\bar S^3}\\
&+\big(\tfrac{11}{4}\bar S^3-3\bar S^2-\tfrac{25}{8}\bar S-\tfrac{51}{8}\big)\z_3+\tfrac{15}{8}\bar S^3\z_5 .
\end{aligned}
\end{equation}

Through this map the Konishi and $(\delta,\ell)=(2,2)$ entries of Table~\ref{tab:phi} and~\eqref{eq:Chat} at $p=2$ reproduce~\eqref{eq:D222} exactly. We use the numerical result for the slope $d_1$ in~\eqref{eq:spinSlope} of the Letter.

\paragraph*{$\z$ rule.} For every state of level $\delta$, we observed that the odd-zeta parts carrying the top power of $\delta$ are universal:
\begin{equation}\label{eq:zrule}
\sum_{k\ge0}f_{2k}\lambda^{-k/2}\supset f_0\exp\!\Big[\frac{2\z_3\delta^2}{\sqrt\lambda}-\frac{3\z_5\delta^3}{\lambda}+\frac{45\z_7\delta^4}{8\lambda^{3/2}}\Big],\qquad
\tau_4\big|_{\z_3}=-3\delta^{3/2},\qquad \tau_6\big|_{\z_5}=\tfrac{15}{2}\delta^{5/2}.
\end{equation}
Only components that cannot receive a product of a zeta value and a state-dependent rational number are fixed. For example, the $\z_3$ parts of $f_4$ and of $\tau_6$ are not fixed. We imposed the consequence of~\eqref{eq:zrule} for the $\z_3$ part of $\avg{f_2\tau_2^2+2f_0\tau_2\tau_4}$, \eqref{eq:zetaMoment}. Its consequences for the $\z_5$ and $\z_3^2$ parts of $\avg{f_4\tau_2+f_2\tau_4+f_0\tau_6}$ and for the $\z_7$, $\z_3\z_5$, $\z_9$ and $\z_3^3$ parts of $\avg{f_6}$ were not imposed, but are satisfied by our solution.

\paragraph*{Second trajectory.}
We construct the cubic moments used to fix $A^{(3)}$ from lower-order amplitudes and a conjecture for the spectrum motivated by~\cite{Julius:2024ewf}. Let $x=\sqrt\delta\,\tau_2$ and $M_j=\avg{f_0x^j}_{\delta,2\delta-4}$, with $M_0,M_1,M_2$ known from $A^{(0)},A^{(1)},A^{(2)}$. For $\delta\ge4$ the trajectory carries four distinct shifts,
\[
x_1=\tfrac12(3\delta^2+3\delta-2),\qquad x_2=\tfrac12(3\delta^2-3\delta-2),\qquad x_3,\ x_4,
\]
through states 4 and 197, through states 3 and 196, and for two parity pairs with $x_{3,4}=\sqrt\delta\,\tau_2^\pm$ in~\eqref{eq:secondShifts}. We assume that trajectory 2 decouples, $f_0=0$, as for states 3 and 196, and that
\[
f_0\big|_{x_1}=\delta\,r_1(\delta),\quad r_1(\delta)=\frac{4^{2-2\delta}\delta^{2\delta-3}(2\delta-3)}{\Gamma(\delta)^2},\qquad x_3+x_4=3\delta^2-\tfrac53\delta+\tfrac12.
\]
The former reproduces states 4 and 197 and the numerical unmixing at $\delta=4$ ($4.0000125\,r_1$); the latter is the simplest rational form matching the numerics at $\delta=4,5$. Then $N_j=M_j-\delta r_1x_1^j$ fixes $x_3x_4=[(x_3+x_4)N_1-N_2]/N_0$, and averaging $(x-x_1)(x-x_3)(x-x_4)=0$ gives
\[
M_3=(x_1+x_3+x_4)\,M_2-(x_1x_3+x_1x_4+x_3x_4)\,M_1+x_1x_3x_4\,M_0.
\]
At $\delta=4$,
\[
M_0=\frac5{12},\quad M_1=\frac{565}{54},\quad M_2=\frac{172345}{648},\qquad x_1=29,\quad x_{3,4}=\frac{251\pm\sqrt{769}}{12},
\]
i.e.\ $x_{3,4}=23.227571$, $18.605763$ against $23.22755$, $18.60575$ from Table~19 of~\cite{Julius:2024ewf}. The resulting weights are positive. At $\delta=5$, $x_{3,4}=\frac{73}2,\frac{92}3$ (our QSC fits give $36.4994(85)$ and $30.6659(79)$).

At $\ell=2$ only the $+$ branch is present, with $\sqrt3\,\tau_2^+=13$ for states 198 and 199. At $\ell=8$ the prediction $\sqrt6\,\tau_2^\pm=(591\pm\sqrt{1809})/12$ agrees with our QSC fits, $52.793(21)$ and $45.704(17)$, respectively. Parentheses denote the fit spread.

We continue the one-loop Bethe roots of one representative per parity pair to higher spin. In $\Delta=\ell+4+\gamma_1 g^2+O(g^4)$, the one-loop coefficients for the $+$ and $-$ branches are respectively $23.33088043$ and $18.28858594$ at spin six, and $24.77510889$ and $19.46715317$ at spin eight. We fit the density QSC dimensions at eleven equally spaced couplings $3\leq g\leq5$. With $w=\sqrt{4\pi g\delta}$ we extrapolate $w(\Delta+2-2w)$ to $1/g=0$ using a $[3/2]$ rational approximant. We estimate the fit spread by varying the fit window and approximant and by repeating the extrapolation for $(\Delta+2)^2/4-w^2$. At spin eight, raising the mode cutoff from 130 to 150 changes both fitted shifts $x_{3,4}$ by less than $5\times10^{-5}$.

We impose
\[
\delta^{3/2}\avg{f_0\tau_2^3}_{\delta,2\delta-4}=\frac{26617655}{3888},\quad\frac{4064409453125}{254803968},\quad\frac{44708445153}{1638400}\qquad(\delta=4,5,6).
\]
Each is necessary, any other three of the levels $\delta=4,\dots,15$ give the same solution, and the solution reproduces the remaining nine. At $(4,0)$ and $(4,2)$ it gives $\frac{3003215}{1944}$ and $\frac{9268709}{1296}$; with $(4,4)$ these obey $\avg{f_0\tau_2^3}\ge\avg{f_0\tau_2^2}^2/\avg{f_0\tau_2}$ ($1544.86\ge1491.86$, $7151.78\ge7000.09$, $6846.10\ge6760.72$). In~\cite{Julius:2024ewf}, the shifts were instead assumed to be quadratic in $\delta$ with rational coefficients; the irrational shifts at $\delta=4$ exclude this, and all its solutions differ from ours at $\delta\ge4$.

For even $\ell=2\delta-4\ge4$, the sum and product of $x_3$ and $x_4$ determine the shifts of the two parity pairs\footnote{In Fast QSC notation~\cite{Gromov:2023hzc}, the states have $\Delta_0=\ell+4$ and oscillator numbers $[0\,\ell\,2\,2\,2\,2\,\ell\,0]$. At $\ell=4$ the pairs have labels $13,14$ ($+$) and $15,16$ ($-$).}. The conjecture agrees with the numerical estimates at $\ell=4,6$ in Table~19 of~\cite{Julius:2024ewf}. We also checked both branches with the QSC at $\ell=6,8$ and the continuation of the $+$ branch to $\ell=2$. In closed form, the conjectured shifts are
\begin{equation}\label{eq:secondShifts}
\tau_2^\pm(\ell)=
\frac{9\ell^2+62\ell+110\pm2\sqrt{16\ell^2+68\ell+241}}
{24\sqrt{(\ell+4)/2}}\,.
\end{equation}

\section{The minimal set}\label{sec:minimal}

\begin{table}[h]
\caption{Minimal set of conditions. ``Free without'' is the number of free directions when only that line is dropped. Each line is necessary.}
\begin{ruledtabular}
\begin{tabular}{p{8.8cm}p{5.0cm}c}
condition & status & free without\\
\hline
residues at $\delta\le15$ (all pole orders, all $T$, each zeta component); low-energy conditions; world-sheet relation~\eqref{eq:wsrel}; leading-trajectory averages & framework (solid) & --\\
polynomial form of $\log\mathcal D_{222}$ at $\delta=1,\dots,4$ & assumption about the form & 3 each\\
coefficient $-\frac{29}{16}+\frac38\z_3$ of $\bar S$ in~\eqref{eq:D222} & candidate closed form, numerically supported & 3\\
$\z_3$ part of $\avg{f_2\tau_2^2+2f_0\tau_2\tau_4}$ from~\eqref{eq:zrule} & conjectural (universality) & 7\\
QSC: $\avg{f_0\tau_2^3}$ at $(2,0)$, $(3,0)$, $(3,2)$; rational part of\\ $\avg{f_2\tau_2^2+2f_0\tau_2\tau_4}_{2,0}$ & solid (QSC spectrum, lower orders) & 1 each\\
$\tau_4$ of states 83, 84 & QSC fits & 1\\
Subleading high-energy limit, \eqref{eq:highEnergy} & conjectural & 18\\
$\avg{f_0\tau_2^3}_{\delta,2\delta-4}$ at $\delta=4,5,6$ from the second-trajectory & numerics $+$ assumptions & 1 each\\
\end{tabular}
\end{ruledtabular}
\end{table}
The residues and the other framework conditions alone leave 72 free parameters; all lines but the last leave 3. In the last line any three levels among $\delta=4,\dots,15$ give the same solution. Both localisation constraints and the Konishi structure constant are withheld throughout. The remaining QSC data, $\tau_6$ of state~4 and $\tau_4$ of states 197 and 198/199, are solid and were imposed as well, but they are not needed: dropping them leaves the solution unchanged. We do not assume that states 3 and 196, whose OPE coefficients vanish in flat space, decouple at higher orders.

\section{OPE data and low-energy coefficients}\label{sec:SMresults}

Tables~\ref{tab:phi} and~\ref{tab:munukappa} list all averages of~\eqref{eq:newavg} at $\delta\le3$ that are not fixed by lower orders or by the leading trajectory. Each entry is the coefficient of the zeta value heading the column. The averages are multiplied by the powers of $\delta$ that make all coefficients rational. The leading-trajectory operators are Konishi $(1,0)$, $(2,2)$ and $(3,4)$. For them $\avg{f_6}=f_6$; the Konishi row is~\eqref{eq:f6}.

\begin{table}[h]
\caption{$\delta^3\avg{f_6}_{\delta,\ell}$. The $\z_9$ component vanishes in every case.}
\label{tab:phi}
\begin{ruledtabular}
\begin{tabular}{lccccccc}
$(\delta,\ell)$ & $1$ & $\z_3$ & $\z_5$ & $\z_3^2$ & $\z_7$ & $\z_3\z_5$ & $\z_3^3$\\
\hline
$(1,0)$ Konishi & $-\frac{6291615}{65536}$ & $-\frac{162253}{1024}$ & $\frac{129}{32}$ & $\frac{245}{16}$ & $\frac{45}8$ & $-6$ & $\frac43$\\[3pt]
$(2,0)$ & $-\frac{183668327}{262144}$ & $\frac{1216131}{512}$ & $\frac{6537}4$ & $-1507$ & $180$ & $-384$ & $\frac{512}3$\\[3pt]
$(2,2)$ & $-\frac{371039493}{262144}$ & $-\frac{3480471}{512}$ & $-\frac{7893}4$ & $3879$ & $540$ & $-1152$ & $512$\\[3pt]
$(3,0)$ & $-\frac{1154372492859}{33554432}$ & $\frac{25310179701}{524288}$ & $\frac{215707455}{16384}$ & $-\frac{174346911}{8192}$ & $\frac{5215995}{4096}$ & $-\frac{1043199}{256}$ & $\frac{347733}{128}$\\[3pt]
$(3,2)$ & $\frac{1220782719681}{67108864}$ & $-\frac{7554859551}{1048576}$ & $\frac{824186259}{32768}$ & $-\frac{530043507}{16384}$ & $\frac{50486895}{8192}$ & $-\frac{10097379}{512}$ & $\frac{3365793}{256}$\\[3pt]
$(3,4)$ & $\frac{421550289765}{67108864}$ & $-\frac{57909452715}{1048576}$ & $-\frac{710064225}{32768}$ & $\frac{870677505}{16384}$ & $\frac{39858075}{8192}$ & $-\frac{7971615}{512}$ & $\frac{2657205}{256}$\\
\end{tabular}
\end{ruledtabular}
\end{table}

\begin{table}[h]
\caption{The spectrum-weighted averages of~\eqref{eq:newavg} at the degenerate levels $\delta\le3$.}
\label{tab:munukappa}
\begin{ruledtabular}
\begin{tabular}{llll}
$(\delta,\ell)$ & $\delta^{3/2}\avg{f_0\tau_2^3}$ & $\delta^2\avg{f_2\tau_2^2+2f_0\tau_2\tau_4}$ & $\delta^{5/2}\avg{f_4\tau_2+f_2\tau_4+f_0\tau_6}$\\
\hline
$(2,0)$ & $128$ & $-\frac{687}{2}+160\z_3$ & $\frac{550087}{1024}-\frac{16871}{16}\z_3-132\z_5+160\z_3^2$\\[3pt]
$(3,0)$ & $\frac{294427}{512}$ & $-\frac{52666759}{16384}+\frac{90531}{64}\z_3$ & $\frac{12075588881}{1048576}-\frac{186631695}{16384}\z_3-\frac{1129221}{1024}\z_5+\frac{136323}{64}\z_3^2$\\[3pt]
$(3,2)$ & $\frac{1787049}{1024}$ & $-\frac{46919547}{32768}+\frac{1254609}{256}\z_3$ & $-\frac{8725960197}{2097152}-\frac{407527767}{32768}\z_3-\frac{9270693}{2048}\z_5+\frac{2224179}{256}\z_3^2$\\
\end{tabular}
\end{ruledtabular}
\end{table}

\paragraph*{Separating the two level-two scalars.}
At $(\delta,\ell)=(2,0)$ two operators are exchanged: state~4, with $f_0=\frac14$ and $\tau_2=4\sqrt2$, and state~3, with $f_0=0$ and $\tau_2=\sqrt2$. The lower orders force $f_2=0$ for state~3. The average $\avg{f_4\tau_2+f_2\tau_4+f_0\tau_6}_{2,0}$ weights $f_4$ of each state by its $\tau_2$, so it is the first quantity that separates the $f_4$ of the two states. The solution, together with the QSC fit for $\tau_6$ of state~4 in Sec.~\ref{sec:SMinputs}, gives
\begin{equation*}
f_4=\tfrac{5}{16}\qquad\text{(state 3)}.
\end{equation*}
So state~3 couples to two stress tensors at relative order $\lambda^{-1}$ at strong coupling.

\paragraph*{Low-energy expansion.} The first few terms in the low-energy expansion of $A^{(3)}(S,T)$ read
\begin{equation}
\begin{aligned}
A^{(3)}(S,T) ={}&
   -\tfrac{2240 }{9}\zeta_3^2
  -\hs_2\tfrac{35498 }{3}\zeta_3 \zeta_5
   -\hs_3 \left(\tfrac{109420 }{9}\zeta_3^3+\tfrac{10313765 }{144}\zeta_9\right)
-\hs_2^2 \left(\tfrac{2057665 }{36}\zeta_5^2+\tfrac{17705795 }{144}\zeta_3 \zeta_7\right) \\
&- \hs_2 \hs_3 \left(\tfrac{4539}{4} \zeta^\text{sv}_{5,3,3}+\tfrac{118953293 }{144}\zeta_{11}+\tfrac{3280390 }{9}\zeta_3^2 \zeta_5\right) + \ldots
\end{aligned}
\end{equation}

\paragraph*{Further OPE data.} For the averaged OPE data in \eqref{eq:newavg} we can find analytic expressions along Regge trajectories. For instance, on the leading Regge trajectory (where these are not actually averages because there is no degeneracy) we find for the OPE coefficients
\begin{equation}
\begin{aligned}
{}& \frac{16^{\delta -1} \delta ^{5-2 \delta } \Gamma (\delta )^2}{2 \delta -1}
\avg{f_6}_{\delta,2\delta-2} = \frac{\delta ^9 \left(12 \zeta _3-7\right){}^3}{1296}+\frac{1}{240} \delta ^8 \left(12 \zeta _3-7\right) \left(-120 \zeta _5+ 660 \zeta _3-323\right)\\
&+\delta ^7 \left(\tfrac{45}{8} \zeta _7-\tfrac{103}{6} \zeta _3^2-\tfrac{99 }{2}\zeta _5+\tfrac{799 }{9}\zeta _3-\tfrac{175433}{7560}\right)
+\delta ^6 \left(\tfrac{29 }{16}\zeta_3^2+\tfrac{151 }{4}\zeta _5-\tfrac{14011 }{96}\zeta _3+\tfrac{188939}{3840}\right)\\
&+\delta ^5 \left(\tfrac{393 }{32}\zeta _5-\tfrac{28669}{288} \zeta _3-\tfrac{71173}{4320}\right)+\delta ^4 \left(\tfrac{24709 }{960}\zeta _3-\tfrac{1203931}{3840}\right)+\delta ^3 \left(\tfrac{6723 }{1024}\zeta _3+\tfrac{154424189}{1658880}\right)\\
   &+ \delta ^2\tfrac{2464507}{20480}-\delta\tfrac{25843093  }{2580480}-\tfrac{299431}{65536},
   \end{aligned}
\end{equation}
and for the combination containing $\tau_6$
\begin{equation}
\begin{aligned}
{}& \frac{16^{\delta -1} \delta ^{\frac92-2 \delta } \Gamma (\delta )^2}{2 \delta -1}
\avg{f_4\tau_2+f_2\tau_4+f_0\tau_6}_{\delta,2\delta-2}
= \frac{1}{48} \delta ^8 (12 \zeta_3-7)^2
+ \delta ^7 \left(-\zeta _3^2-\tfrac{9 }{2}\zeta _5+\tfrac{1261 }{24}\zeta _3-\tfrac{40297}{1440}\right)\\
&+\delta ^6 \left(-4 \zeta _3^2+\tfrac{3 }{2}\zeta _5-\tfrac{403 }{12}\zeta _3+\tfrac{252013}{2880}\right)
+\delta ^5 \left(\tfrac{9 }{2}\zeta _5-\tfrac{1471 }{96}\zeta _3-\tfrac{546187}{5760}\right)+\delta ^4 \left(-\tfrac{247 }{96}\zeta _3+\tfrac{91003}{4608}\right)\\
   &+\delta ^3 \left(\tfrac{3 }{32}\zeta _3+\tfrac{18361}{11520}\right)-\delta ^2\tfrac{11758067 }{184320}+\delta\tfrac{333523  }{61440}+\tfrac{8051}{2048}.
   \end{aligned}
\end{equation}
All averages of~\eqref{eq:newavg} for $\delta\le15$, are included in the ancillary file \texttt{A3\_ope\_and\_d.tsv}.

\section{The integrand at third order}\label{sec:G3}

The solution can be written in the form of~\eqref{eq:insertion} with $1/U$ and polynomials of degree $2k-1=5$ (Sec.~\ref{sec:ansatz}):
\begin{equation}\label{eq:G3}
G^{(3)}(S,T,z)=\frac1U\sum_{\zeta,w,\pm}\zeta\,q^\pm_w(S,T)\,\cL^\pm_w(z),\qquad
\cL^\pm_w(z)=\cL_w(z)\pm\cL_w(1-z)+\cL_w(\bar z)\pm\cL_w(1-\bar z),
\end{equation}
with $A^{(3)}(S,T)=B^{(3)}(S,T)+B^{(3)}(U,T)+B^{(3)}(S,U)$ and $B^{(3)}$ as in~\eqref{eq:ansatz}. Here $\zeta\in\{1,\z_3,\z_5,\z_3^2,\z_7,\z_3\z_5,\z_9,\z_3^3\}$, the word $w$ in the letters $0,1$ has length $9$ minus the weight of $\zeta$, and $\cL_w$ are the SVMPLs with $\partial_z\cL_{0w}=\cL_w/z$, $\partial_z\cL_{1w}=\cL_w/(z-1)$ and $\cL_{0^n}=\frac1{n!}\log^n|z|^2$. For each orbit of words under reversal and the exchange $0\leftrightarrow1$ one representative appears; for the empty word the function is $1$. Table~\ref{tab:G3} lists all 274 nonzero $q^\pm_w$.

$G^{(3)}$ is defined only up to the 244 ambiguities of the ansatz, which change the integrand but not $A^{(3)}$. We used them to reach the form~\eqref{eq:G3} and to make the coefficients small. The file \texttt{A3\_integrand.wl} contains the same integrand.

\input{G3table}

\clearpage
\input{spin4_data}

%% file: G3table.tex
\begingroup\footnotesize
\setlength{\tabcolsep}{1.5pt}
\setlength{\aboverulesep}{0pt}\setlength{\belowrulesep}{0pt}
\def\Gstrut{\rule[-2.6pt]{0pt}{9.6pt}}
\def\shaderow#1{\noalign{\begingroup\color{#1}\hrule height 7pt depth 2.6pt\endgroup\vskip-9.6pt}}
\begin{longtable}{@{\Gstrut}lcrrrr@{\hspace{1.2em}}lcrrrr@{}}
\caption{The polynomials $q^\pm_w=\frac1d\big[a\,(S^5\pm T^5)+b\,(S^4T\pm ST^4)+c\,(S^3T^2\pm S^2T^3)\big]$ of Eq.~\eqref{eq:G3}, grouped by the zeta value $\zeta$ they multiply and read row by row. $\emptyset$ is the empty word, for which the function is $1$. Words not listed do not appear.}\label{tab:G3}\\
\toprule
\shaderow{gray!25}$w$ & $\pm$ & $d$ & $a$ & $b$ & $c$ & $w$ & $\pm$ & $d$ & $a$ & $b$ & $c$\\
\endfirsthead
\toprule
\shaderow{gray!25}$w$ & $\pm$ & $d$ & $a$ & $b$ & $c$ & $w$ & $\pm$ & $d$ & $a$ & $b$ & $c$\\
\endhead
\bottomrule
\endfoot
\midrule
\shaderow{gray!10}\multicolumn{12}{@{\Gstrut\hspace{2pt}}l}{$\zeta=1$}\\
\texttt{000000000} & $+$ & 192 & $-1605091$ & $-4664883$ & $-2759012$ & \texttt{000000001} & $+$ & 144 & $-181302$ & $-859619$ & $-2639635$ \\
\texttt{000000010} & $+$ & 432 & $-2805921$ & $-7320669$ & $-15900598$ & \texttt{000000011} & $+$ & 432 & $-49194$ & $34995462$ & $78418025$ \\
\texttt{000000100} & $+$ & 144 & $8155889$ & $17653298$ & $11324141$ & \texttt{000000101} & $+$ & 432 & $3056232$ & $24295675$ & $60152200$ \\
\texttt{000000110} & $+$ & 432 & $-7937754$ & $-20240382$ & $-9726757$ & \texttt{000000111} & $+$ & 216 & $-294372$ & $-13515403$ & $-40043166$ \\
\texttt{000001000} & $+$ & 432 & $-30377688$ & $-59299374$ & $-29124599$ & \texttt{000001001} & $+$ & 864 & $33586359$ & $26127904$ & $-52186241$ \\
\texttt{000001010} & $+$ & 864 & $19243725$ & $138423632$ & $174988569$ & \texttt{000001011} & $+$ & 432 & $300906$ & $-27036261$ & $-40319159$ \\
\texttt{000001100} & $+$ & 864 & $8774139$ & $10181931$ & $-6757546$ & \texttt{000001101} & $+$ & 72 & $-57264$ & $708179$ & $2158701$ \\
\texttt{000001110} & $+$ & 432 & $145530$ & $-22408259$ & $-21347169$ & \texttt{000001111} & $+$ & 216 & $115452$ & $9326798$ & $13564489$ \\
\texttt{000010000} & $+$ & 576 & $34058178$ & $64173987$ & $20914105$ & \texttt{000010001} & $+$ & 864 & $-26153019$ & $67180784$ & $244488537$ \\
\texttt{000010010} & $+$ & 864 & $-30317130$ & $-54211839$ & $201457$ & \texttt{000010011} & $+$ & 432 & $-4788$ & $-44896154$ & $-116324857$ \\
\texttt{000010100} & $+$ & 432 & $-16172466$ & $-75907435$ & $-78939342$ & \texttt{000010101} & $+$ & 432 & $-713610$ & $-17496785$ & $-71561168$ \\
\texttt{000010110} & $+$ & 432 & $-211842$ & $22468325$ & $28590884$ & \texttt{000010111} & $+$ & 432 & $314244$ & $-5710142$ & $21829443$ \\
\texttt{000011000} & $+$ & 864 & $-12061851$ & $-23178468$ & $2177285$ & \texttt{000011001} & $+$ & 432 & $168921$ & $-14504709$ & $-39044563$ \\
\texttt{000011010} & $+$ & 432 & $261729$ & $-22373456$ & $-44720541$ & \texttt{000011011} & $+$ & 216 & $-179622$ & $-4178689$ & $-1276777$ \\
\texttt{000011100} & $+$ & 432 & $-107019$ & $23137016$ & $10908418$ & \texttt{000011101} & $+$ & 36 & $-261$ & $-4042$ & $1850003$ \\
\texttt{000011110} & $+$ & 144 & $0$ & $-150660$ & $2950787$ & \texttt{000100001} & $+$ & 864 & $27207945$ & $-94910028$ & $-271659061$ \\
\texttt{000100010} & $+$ & 864 & $17282124$ & $84381637$ & $100200657$ & \texttt{000100011} & $+$ & 216 & $130527$ & $5414530$ & $10048584$ \\
\texttt{000100100} & $+$ & 864 & $3888261$ & $9190260$ & $286409$ & \texttt{000100101} & $+$ & 432 & $5967$ & $31114777$ & $49520423$ \\
\texttt{000100110} & $+$ & 432 & $-49824$ & $-11743414$ & $-21649593$ & \texttt{000100111} & $+$ & 432 & $72648$ & $5182878$ & $24823795$ \\
\texttt{000101000} & $+$ & 864 & $10701435$ & $67265026$ & $79171982$ & \texttt{000101001} & $+$ & 144 & $97914$ & $9614809$ & $21795646$ \\
\texttt{000101010} & $+$ & 216 & $338985$ & $-27652225$ & $-40668877$ & \texttt{000101011} & $+$ & 216 & $-201294$ & $1769859$ & $371392$ \\
\texttt{000101100} & $+$ & 432 & $227340$ & $-22450343$ & $-45397399$ & \texttt{000101101} & $+$ & 216 & $-111087$ & $-3938488$ & $-7282024$ \\
\texttt{000101110} & $+$ & 432 & $-76194$ & $23729524$ & $34892665$ & \texttt{000110001} & $+$ & 432 & $-143208$ & $10544164$ & $11988577$ \\
\texttt{000110010} & $+$ & 432 & $-48357$ & $-11366521$ & $-21535278$ & \texttt{000110011} & $+$ & 144 & $2628$ & $-915187$ & $1716589$ \\
\texttt{000110100} & $+$ & 432 & $-201114$ & $22281665$ & $39750991$ & \texttt{000110101} & $+$ & 432 & $43866$ & $-11653901$ & $-14965429$ \\
\texttt{000110110} & $+$ & 432 & $303966$ & $9282355$ & $13134657$ & \texttt{000111000} & $+$ & 864 & $138960$ & $-22866485$ & $-19890388$ \\
\texttt{000111001} & $+$ & 432 & $-172782$ & $2924305$ & $-3308427$ & \texttt{000111010} & $+$ & 432 & $-76194$ & $23812216$ & $28912207$ \\
\texttt{000111011} & $+$ & 432 & $318456$ & $15309607$ & $31777748$ & \texttt{000111100} & $+$ & 216 & $0$ & $200988$ & $3471361$ \\
\texttt{000111101} & $+$ & 432 & $489546$ & $953689$ & $30408301$ & \texttt{000111110} & $+$ & 432 & $-130518$ & $-11559366$ & $-42378923$ \\
\texttt{001000001} & $+$ & 864 & $-33043713$ & $110596318$ & $258402361$ & \texttt{001000010} & $+$ & 864 & $-21193626$ & $-49619187$ & $-22509251$ \\
\texttt{001000011} & $+$ & 432 & $88308$ & $-63050881$ & $-121876001$ & \texttt{001000100} & $+$ & 1728 & $-11621547$ & $-66525922$ & $-89781867$ \\
\texttt{001000101} & $+$ & 432 & $-465237$ & $-43424126$ & $-69656034$ & \texttt{001000110} & $+$ & 216 & $-86175$ & $5213285$ & $5209132$ \\
\texttt{001001001} & $+$ & 432 & $-58482$ & $-33726737$ & $-40912061$ & \texttt{001001010} & $+$ & 432 & $185643$ & $-22861922$ & $-32424537$ \\
\texttt{001001011} & $+$ & 432 & $-41058$ & $17428481$ & $24358647$ & \texttt{001001100} & $+$ & 216 & $38124$ & $5777045$ & $16521467$ \\
\texttt{001001101} & $+$ & 432 & $107568$ & $28339479$ & $24318581$ & \texttt{001001110} & $+$ & 432 & $-54234$ & $6549191$ & $-1979652$ \\
\texttt{001010001} & $+$ & 216 & $-158283$ & $-25480169$ & $-42587522$ & \texttt{001010010} & $+$ & 432 & $-139221$ & $22502840$ & $28989479$ \\
\texttt{001010011} & $+$ & 216 & $-22239$ & $5887051$ & $13892144$ & \texttt{001010100} & $+$ & 432 & $-330327$ & $27807853$ & $55138605$ \\
\texttt{001010101} & $+$ & 72 & $70308$ & $3971227$ & $3975982$ & \texttt{001010110} & $+$ & 216 & $138519$ & $-5070353$ & $-11672045$ \\
\texttt{001011001} & $+$ & 216 & $-8775$ & $10298480$ & $9349424$ & \texttt{001011010} & $+$ & 72 & $0$ & $27258$ & $-51149$ \\
\texttt{001011100} & $+$ & 432 & $76194$ & $-23816860$ & $-47147525$ & \texttt{001011101} & $+$ & 432 & $-75888$ & $-18549115$ & $-7709620$ \\
\texttt{001011110} & $+$ & 72 & $-10071$ & $-538237$ & $-3863374$ & \texttt{001100001} & $+$ & 432 & $31221$ & $-3339838$ & $20182770$ \\
\texttt{001100010} & $+$ & 432 & $195408$ & $-7259767$ & $-17726838$ & \texttt{001100011} & $+$ & 216 & $-73917$ & $3449825$ & $2838883$ \\
\texttt{001100101} & $+$ & 216 & $-94977$ & $5205536$ & $-32962$ & \texttt{001100110} & $+$ & 72 & $0$ & $-8125$ & $-15335$ \\
\texttt{001101001} & $+$ & 216 & $-6066$ & $2448010$ & $-363419$ & \texttt{001101010} & $+$ & 216 & $-138519$ & $4982321$ & $10079267$ \\
\texttt{001101100} & $+$ & 864 & $-303966$ & $-8888827$ & $-13338925$ & \texttt{001101101} & $+$ & 432 & $220986$ & $-6807224$ & $10404441$ \\
\texttt{001101110} & $+$ & 432 & $204444$ & $6872846$ & $-3307169$ & \texttt{001110001} & $+$ & 432 & $89370$ & $15803984$ & $22056723$ \\
\texttt{001110010} & $+$ & 432 & $54234$ & $-7005167$ & $4381890$ & \texttt{001110101} & $+$ & 432 & $6534$ & $-14439582$ & $-7023281$ \\
\texttt{001110110} & $+$ & 216 & $-82296$ & $-3404755$ & $-7837188$ & \texttt{001111001} & $+$ & 432 & $-238788$ & $-12292114$ & $-3813961$ \\
\texttt{001111010} & $+$ & 216 & $48087$ & $1592379$ & $-6876424$ & \texttt{001111100} & $+$ & 432 & $79029$ & $5351127$ & $18863488$ \\
\texttt{001111101} & $+$ & 144 & $-36306$ & $15377658$ & $16208941$ & \texttt{001111110} & $+$ & 108 & $-12285$ & $4037025$ & $16562365$ \\
\texttt{010000001} & $+$ & 432 & $-2413596$ & $-57181928$ & $-108123245$ & \texttt{010000010} & $+$ & 1728 & $45233907$ & $-51560891$ & $-139890088$ \\
\texttt{010000101} & $+$ & 432 & $-281322$ & $21453329$ & $43514495$ & \texttt{010000110} & $+$ & 432 & $-90108$ & $38469977$ & $35474770$ \\
\texttt{010001001} & $+$ & 432 & $465165$ & $24749006$ & $27143004$ & \texttt{010001010} & $+$ & 432 & $206676$ & $-859462$ & $-6948961$ \\
\texttt{010001101} & $+$ & 432 & $-37782$ & $-4394835$ & $-9343859$ & \texttt{010001110} & $+$ & 216 & $14292$ & $-6032141$ & $-6742607$ \\
\texttt{010010001} & $+$ & 432 & $-311283$ & $-2189788$ & $-3170261$ & \texttt{010010010} & $+$ & 216 & $21645$ & $7985969$ & $9106336$ \\
\texttt{010010101} & $+$ & 108 & $106956$ & $2436209$ & $3804026$ & \texttt{010010110} & $+$ & 216 & $7695$ & $-6887467$ & $-3563692$ \\
\texttt{010011001} & $+$ & 36 & $1611$ & $-713806$ & $-276969$ & \texttt{010011010} & $+$ & 216 & $7146$ & $-5939525$ & $-5180075$ \\
\texttt{010011110} & $+$ & 432 & $282096$ & $12277336$ & $4868453$ & \texttt{010100001} & $+$ & 432 & $405522$ & $39048122$ & $73139525$ \\
\texttt{010100101} & $+$ & 72 & $-24351$ & $-1286024$ & $-1972918$ & \texttt{010100110} & $+$ & 216 & $78984$ & $-841427$ & $3300985$ \\
\texttt{010101001} & $+$ & 216 & $-213525$ & $-13470679$ & $-13253485$ & \texttt{010101010} & $+$ & 48 & $-17277$ & $70633$ & $-20281$ \\
\texttt{010101110} & $+$ & 72 & $55659$ & $3126574$ & $5553704$ & \texttt{010110001} & $+$ & 432 & $123192$ & $-8668566$ & $-866455$ \\
\texttt{010110110} & $+$ & 432 & $101232$ & $-1049273$ & $-13760599$ & \texttt{010111001} & $+$ & 216 & $-73638$ & $4479478$ & $2716721$ \\
\texttt{010111010} & $+$ & 288 & $105402$ & $5569577$ & $8526143$ & \texttt{010111110} & $+$ & 216 & $-304371$ & $-26068991$ & $-43617810$ \\
\texttt{011000001} & $+$ & 72 & $119550$ & $-1523575$ & $62641$ & \texttt{011000110} & $+$ & 864 & $185328$ & $-21971823$ & $-10876628$ \\
\texttt{011001001} & $+$ & 216 & $-174528$ & $-3306436$ & $-4577501$ & \texttt{011001110} & $+$ & 432 & $82638$ & $10257351$ & $11901842$ \\
\texttt{011010001} & $+$ & 144 & $-12498$ & $4830068$ & $3261215$ & \texttt{011010110} & $+$ & 864 & $96408$ & $-8984654$ & $-34855379$ \\
\texttt{011011110} & $+$ & 432 & $-390150$ & $53075479$ & $135342929$ & \texttt{011100001} & $+$ & 432 & $-412056$ & $-6975158$ & $-29288015$ \\
\texttt{011101110} & $+$ & 864 & $-622296$ & $-53711333$ & $-91745880$ & \texttt{011111110} & $+$ & 864 & $902340$ & $-3240028$ & $-36034467$ \\
\texttt{000000000} & $-$ & 192 & $-1605091$ & $-4865403$ & $-3260312$ & \texttt{000000001} & $-$ & 144 & $119478$ & $-107669$ & $-227147$ \\
\texttt{000000010} & $-$ & 144 & $-1236087$ & $-2891393$ & $-1555166$ & \texttt{000000011} & $-$ & 8 & $-911$ & $1524$ & $2435$ \\
\texttt{000000100} & $-$ & 144 & $8456669$ & $18405248$ & $9872217$ & \texttt{000000101} & $-$ & 144 & $717964$ & $2040205$ & $1422381$ \\
\texttt{000000110} & $-$ & 72 & $-1322959$ & $-3438815$ & $-2131768$ & \texttt{000001000} & $-$ & 144 & $-10426676$ & $-20217628$ & $-9818351$ \\
\texttt{000001001} & $-$ & 288 & $11195453$ & $25311948$ & $14164051$ & \texttt{000001010} & $-$ & 288 & $7016135$ & $16832416$ & $9688661$ \\
\texttt{000001011} & $-$ & 8 & $63$ & $-63$ & $-126$ & \texttt{000001100} & $-$ & 288 & $2924713$ & $3755177$ & $871228$ \\
\texttt{000001101} & $-$ & 6 & $-917$ & $917$ & $508$ & \texttt{000001110} & $-$ & 24 & $2141$ & $-2141$ & $-4282$ \\
\texttt{000010000} & $-$ & 192 & $11553246$ & $21892629$ & $10344211$ & \texttt{000010001} & $-$ & 288 & $-9319233$ & $-15575548$ & $-6263557$ \\
\texttt{000010010} & $-$ & 288 & $-10105710$ & $-18124421$ & $-8135291$ & \texttt{000010100} & $-$ & 144 & $-5691602$ & $-10604353$ & $-4848941$ \\
\texttt{000010101} & $-$ & 24 & $-203$ & $-196434$ & $-206866$ & \texttt{000010110} & $-$ & 8 & $287$ & $-287$ & $-574$ \\
\texttt{000011000} & $-$ & 288 & $-4020617$ & $-7852876$ & $-3809375$ & \texttt{000011001} & $-$ & 48 & $-3279$ & $3279$ & $2744$ \\
\texttt{000011010} & $-$ & 48 & $3821$ & $-3821$ & $-6654$ & \texttt{000011100} & $-$ & 16 & $-1$ & $1$ & $2$ \\
\texttt{000100001} & $-$ & 288 & $9069315$ & $19837636$ & $10775563$ & \texttt{000100010} & $-$ & 288 & $6362268$ & $14296747$ & $7878871$ \\
\texttt{000100011} & $-$ & 24 & $-3233$ & $3233$ & $6466$ & \texttt{000100100} & $-$ & 96 & $432029$ & $880028$ & $486859$ \\
\texttt{000100101} & $-$ & 48 & $-21651$ & $21651$ & $23872$ & \texttt{000100110} & $-$ & 24 & $1489$ & $-1489$ & $-2978$ \\
\texttt{000101000} & $-$ & 288 & $3867925$ & $7633898$ & $3765973$ & \texttt{000101010} & $-$ & 12 & $-3307$ & $3307$ & $6614$ \\
\texttt{000101011} & $-$ & 1 & $0$ & $3$ & $3$ & \texttt{000101100} & $-$ & 8 & $0$ & $0$ & $-73$ \\
\texttt{000110001} & $-$ & 24 & $6133$ & $-6133$ & $-12266$ & \texttt{000110010} & $-$ & 16 & $1047$ & $-1047$ & $-1950$ \\
\texttt{000110100} & $-$ & 24 & $1457$ & $-1457$ & $-3189$ & \texttt{000111000} & $-$ & 1 & $37$ & $-37$ & $-74$ \\
\texttt{001000001} & $-$ & 288 & $-11616131$ & $-24637778$ & $-13069203$ & \texttt{001000010} & $-$ & 288 & $-7064542$ & $-16854105$ & $-9789563$ \\
\texttt{001000011} & $-$ & 24 & $9745$ & $-9745$ & $-19490$ & \texttt{001000100} & $-$ & 192 & $-1491803$ & $-2805486$ & $-1276611$ \\
\texttt{001000101} & $-$ & 48 & $16063$ & $-16063$ & $-41394$ & \texttt{001000110} & $-$ & 12 & $2257$ & $-2257$ & $-4514$ \\
\texttt{001001001} & $-$ & 3 & $1724$ & $-1724$ & $-3448$ & \texttt{001001010} & $-$ & 48 & $799$ & $-799$ & $2180$ \\
\texttt{001001100} & $-$ & 8 & $-7$ & $7$ & $-58$ & \texttt{001010001} & $-$ & 4 & $1991$ & $-1991$ & $-3982$ \\
\texttt{001010010} & $-$ & 48 & $4359$ & $-4359$ & $-12496$ & \texttt{001010011} & $-$ & 12 & $159$ & $125$ & $213$ \\
\texttt{001010100} & $-$ & 6 & $947$ & $-947$ & $-1894$ & \texttt{001010110} & $-$ & 4 & $0$ & $0$ & $11$ \\
\texttt{001100001} & $-$ & 48 & $24589$ & $358231$ & $337456$ & \texttt{001100010} & $-$ & 48 & $-6466$ & $360835$ & $367301$ \\
\texttt{001100101} & $-$ & 8 & $0$ & $0$ & $-1$ & \texttt{001100110} & $-$ & 8 & $0$ & $19$ & $19$ \\
\texttt{001101001} & $-$ & 8 & $0$ & $-63$ & $10$ & \texttt{001101010} & $-$ & 6 & $0$ & $-47$ & $60$ \\
\texttt{001101100} & $-$ & 8 & $0$ & $-5$ & $-5$ & \texttt{001110001} & $-$ & 8 & $-11$ & $-68$ & $-57$ \\
\texttt{001110010} & $-$ & 4 & $0$ & $41$ & $41$ & \texttt{010000001} & $-$ & 36 & $-201133$ & $353864$ & $529962$ \\
\texttt{010000010} & $-$ & 576 & $15679529$ & $27542247$ & $11862718$ & \texttt{010000101} & $-$ & 72 & $11397$ & $-61004$ & $-72401$ \\
\texttt{010000110} & $-$ & 72 & $-26397$ & $982552$ & $1008949$ & \texttt{010001001} & $-$ & 144 & $5313$ & $-2787575$ & $-2765084$ \\
\texttt{010001010} & $-$ & 72 & $-34938$ & $-67183$ & $-32245$ & \texttt{010001101} & $-$ & 1 & $0$ & $21$ & $21$ \\
\texttt{010001110} & $-$ & 8 & $0$ & $-23$ & $-23$ & \texttt{010010001} & $-$ & 144 & $107907$ & $-1351667$ & $-1401284$ \\
\texttt{010010010} & $-$ & 288 & $-73386$ & $-486347$ & $-412961$ & \texttt{010010101} & $-$ & 24 & $-3198$ & $-7883$ & $-2862$ \\
\texttt{010010110} & $-$ & 8 & $0$ & $21$ & $21$ & \texttt{010011001} & $-$ & 24 & $-703$ & $-1004$ & $-517$ \\
\texttt{010011010} & $-$ & 8 & $0$ & $131$ & $58$ & \texttt{010100001} & $-$ & 72 & $23814$ & $-1349192$ & $-1341101$ \\
\texttt{010100101} & $-$ & 24 & $0$ & $1943$ & $54$ & \texttt{010100110} & $-$ & 24 & $0$ & $434$ & $159$ \\
\texttt{010101001} & $-$ & 24 & $1283$ & $2629$ & $1412$ & \texttt{010101010} & $-$ & 2 & $0$ & $5$ & $5$ \\
\texttt{010110001} & $-$ & 24 & $-4229$ & $-8012$ & $-4277$ & \texttt{011000001} & $-$ & 72 & $18663$ & $684065$ & $681314$ \\
\texttt{011000110} & $-$ & 16 & $0$ & $47$ & $47$ & \texttt{011001001} & $-$ & 6 & $-187$ & $-377$ & $-190$ \\
\texttt{011010001} & $-$ & 24 & $1076$ & $2095$ & $1019$ & \texttt{011100001} & $-$ & 24 & $-1090$ & $-2387$ & $-1297$ \\
\midrule
\shaderow{gray!10}\multicolumn{12}{@{\Gstrut\hspace{2pt}}l}{$\zeta=\z_3$}\\
\texttt{000000} & $+$ & 16 & $0$ & $28213$ & $84639$ & \texttt{000001} & $+$ & 144 & $-8217281$ & $-20006750$ & $-11949116$ \\
\texttt{000010} & $+$ & 432 & $47000361$ & $126819215$ & $102774254$ & \texttt{000011} & $+$ & 216 & $-99351$ & $164839468$ & $267578486$ \\
\texttt{000100} & $+$ & 432 & $333648$ & $81145643$ & $224972232$ & \texttt{000101} & $+$ & 108 & $-224478$ & $27923262$ & $14130119$ \\
\texttt{000110} & $+$ & 432 & $-106992$ & $-22741283$ & $-116426210$ & \texttt{000111} & $+$ & 432 & $817560$ & $-127103165$ & $12924365$ \\
\texttt{001001} & $+$ & 432 & $63234$ & $60827109$ & $33266927$ & \texttt{001010} & $+$ & 216 & $460071$ & $-33689548$ & $-59599145$ \\
\texttt{001011} & $+$ & 216 & $-328824$ & $-19035760$ & $7096853$ & \texttt{001100} & $+$ & 864 & $723024$ & $-71406279$ & $-138255157$ \\
\texttt{001101} & $+$ & 144 & $579666$ & $-10658527$ & $-19797671$ & \texttt{001110} & $+$ & 72 & $1689$ & $483875$ & $3353361$ \\
\texttt{010001} & $+$ & 432 & $-2928492$ & $-87117412$ & $-147829805$ & \texttt{010010} & $+$ & 864 & $507024$ & $-71582545$ & $-59012775$ \\
\texttt{010101} & $+$ & 108 & $621279$ & $15306589$ & $22760250$ & \texttt{010110} & $+$ & 432 & $-1854792$ & $-34320487$ & $10605883$ \\
\texttt{011001} & $+$ & 432 & $774432$ & $-7207627$ & $-23860467$ & \texttt{011110} & $+$ & 216 & $507834$ & $50828161$ & $85873312$ \\
\texttt{000000} & $-$ & 48 & $0$ & $-28213$ & $-28213$ & \texttt{000001} & $-$ & 432 & $-24095031$ & $-62092762$ & $-36480871$ \\
\texttt{000010} & $-$ & 432 & $49031697$ & $131897555$ & $82732262$ & \texttt{000100} & $-$ & 108 & $0$ & $3146663$ & $3011708$ \\
\texttt{000101} & $-$ & 4 & $0$ & $0$ & $-5261$ & \texttt{000110} & $-$ & 3 & $0$ & $0$ & $2425$ \\
\texttt{001001} & $-$ & 432 & $-923058$ & $5639003$ & $6547877$ & \texttt{001010} & $-$ & 72 & $4695$ & $6017099$ & $6104600$ \\
\texttt{001100} & $-$ & 96 & $6412$ & $-5646497$ & $-5747541$ & \texttt{001110} & $-$ & 8 & $-12038$ & $-25419$ & $-11451$ \\
\texttt{010001} & $-$ & 144 & $-67632$ & $-8601133$ & $-8895133$ & \texttt{010010} & $-$ & 864 & $-620136$ & $-69666229$ & $-69835285$ \\
\midrule
\shaderow{gray!10}\multicolumn{12}{@{\Gstrut\hspace{2pt}}l}{$\zeta=\z_5$}\\
\texttt{0000} & $+$ & 72 & $20282653$ & $20957239$ & $9660451$ & \texttt{0001} & $+$ & 216 & $-190060428$ & $-365799821$ & $-493082511$ \\
\texttt{0010} & $+$ & 864 & $4514922$ & $-280758353$ & $-994439501$ & \texttt{0011} & $+$ & 864 & $-3002094$ & $1969965291$ & $4421167987$ \\
\texttt{0101} & $+$ & 864 & $2347542$ & $-788435005$ & $-1271811139$ & \texttt{0110} & $+$ & 864 & $-2388096$ & $83098034$ & $776619773$ \\
\texttt{0000} & $-$ & 72 & $20282653$ & $20346499$ & $8133601$ & \texttt{0001} & $-$ & 144 & $-131189300$ & $-282243461$ & $-183291883$ \\
\texttt{0110} & $-$ & 72 & $429876$ & $-429876$ & $-8908771$ &&&&& \\
\midrule
\shaderow{gray!10}\multicolumn{12}{@{\Gstrut\hspace{2pt}}l}{$\zeta=\z_3^2$}\\
\texttt{000} & $+$ & 27 & $0$ & $2240$ & $5600$ & \texttt{001} & $+$ & 216 & $4243877$ & $-39813006$ & $-412574870$ \\
\texttt{010} & $+$ & 432 & $3117746$ & $47265283$ & $187286730$ & \texttt{001} & $-$ & 432 & $-4463746$ & $-115479545$ & $-110961547$ \\
\texttt{010} & $-$ & 48 & $-16136$ & $14885891$ & $15105207$ &&&&& \\
\midrule
\shaderow{gray!10}\multicolumn{12}{@{\Gstrut\hspace{2pt}}l}{$\zeta=\z_7$}\\
\texttt{00} & $+$ & 576 & $0$ & $5140004858$ & $10630388051$ & \texttt{01} & $+$ & 6912 & $-10623932850$ & $3006050139$ & $15623568248$ \\
\texttt{00} & $-$ & 288 & $0$ & $0$ & $-369937349$ &&&&& \\
\midrule
\shaderow{gray!10}\multicolumn{12}{@{\Gstrut\hspace{2pt}}l}{$\zeta=\z_3\z_5$}\\
\texttt{0} & $+$ & 108 & $0$ & $37629808$ & $103322231$ &&&&& \\
\midrule
\shaderow{gray!10}\multicolumn{12}{@{\Gstrut\hspace{2pt}}l}{$\zeta=\z_9$}\\
$\emptyset$ & $+$ & 3888 & $-33780182625$ & $33780182625$ & $111713395838$ &&&&& \\
\midrule
\shaderow{gray!10}\multicolumn{12}{@{\Gstrut\hspace{2pt}}l}{$\zeta=\z_3^3$}\\
$\emptyset$ & $+$ & 324 & $5604396$ & $-5604396$ & $-1828489079$ &&&&& \\
\end{longtable}
\endgroup

%% file: spin4_data.tex
\section{Numerical data}\label{sec:spinFourData}
Table~\ref{tab:spinFourData} lists the finite-coupling data for the twist-two state with mode number one,
$(\delta,\ell)=(2,2)$, obtained using the methods of \cite{Ekhammar:2026sli}. Here $g=\sqrt{\lambda}/(4\pi)$ and $\bar\Delta=\tau+4$ denotes the dimension of the spin-four $\mathfrak{sl}(2)$ descendant.
For two half-BPS operators of dimension two, $C_2=\mathcal N\mathcal A\mathcal B_2$.
Writing $\mathcal D_B$ for the pole-free bottom factor, we have
\[
 \mathcal D_B=
 \frac{32\,e^{-4\gamma_{\rm E}}\,\lambda^2}
 {\Gamma(4-\bar\Delta/2)\,\Gamma(4+\bar\Delta/2)}\,\mathcal B_2\,,
 \qquad
 \mathcal D_{222}(4)=
 \frac{e^{4\gamma_{\rm E}}\sqrt{\bar\Delta+3}}{8\lambda}
 \binom{\bar\Delta+2}{1+\bar\Delta/2}\,\mathcal N\mathcal A\,\mathcal D_B\,,
\]
where $\gamma_{\rm E}$ is Euler's constant.

\begin{table}[!hb]
\renewcommand{\arraystretch}{0.92}
\caption{Finite-coupling data for the spin-four state. Both $\mathcal D_B$ and $\mathcal D_{222}(4)$ tend to one at strong coupling.
Parentheses in the $\mathcal N\mathcal A$ and $\mathcal D_{222}(4)$ columns estimate the sensitivity of the last digits to grid refinement of the normalisation $\mathcal N$. Where additional grid tests are included, we use the full observed spread. These estimates exclude systematic errors common to the grids.}
\label{tab:spinFourData}
\begin{ruledtabular}
\begin{tabular}{lllll}
$g$ & $\bar\Delta$ & $\mathcal N\mathcal A$ & $\mathcal D_B$ & $\mathcal D_{222}(4)$ \\
\hline
0.2 & 6.58016163183 & 0.093829513946154(59) & 0.0870265523999 & 0.50966731660156(32) \\
0.4 & 7.76239631946 & 0.067570566490(14) & 0.349707449491 & 0.83434777258(18) \\
0.6 & 8.96780295447 & 0.051441477030(27) & 0.495425729779 & 0.92012216939(48) \\
0.8 & 10.0508015291 & 0.038651079933(84) & 0.574122239283 & 0.9530301548(21) \\
1.0 & 11.0248308272 & 0.02861295600(13) & 0.628484508368 & 0.9696471791(43) \\
1.2 & 11.9158383371 & 0.02107980985093(13) & 0.669723698688 & 0.9792981544122(62) \\
1.4 & 12.7420855249 & 0.01553928726036(70) & 0.702394778695 & 0.985406247943(45) \\
1.6 & 13.5161032164 & 0.0114915845836(27) & 0.729019304374 & 0.98950485375(23) \\
1.8 & 14.2468396224 & 0.008535787247701(73) & 0.751177574159 & 0.9923746658554(85) \\
2.0 & 14.9409355283 & 0.006371735574636(52) & 0.769928373356 & 0.9944503132883(81) \\
2.2 & 15.6034788533 & 0.0047808503083(12) & 0.786013701168 & 0.99599032886(25) \\
2.4 & 16.2384706839 & 0.0036056780426(40) & 0.799971396008 & 0.9971565932(11) \\
2.6 & 16.8491258796 & 0.0027331310610(17) & 0.812201920586 & 0.99805471918(62) \\
2.8 & 17.4380745170 & 0.0020819002462(49) & 0.823010131630 & 0.9987559736(23) \\
3.0 & 18.0075013776 & 0.001593339120(10) & 0.832632494319 & 0.9993098239(64) \\
3.2 & 18.5592452829 & 0.001224965033039(37) & 0.841255407364 & 0.999751440684(30) \\
3.4 & 19.0948715681 & 0.000945853792912(51) & 0.849027885683 & 1.000106353177(54) \\
3.6 & 19.6157260816 & 0.000733378963498(53) & 0.856070545699 & 1.000393428833(72) \\
3.8 & 20.1229761677 & 0.000570898816474(38) & 0.862482101568 & 1.000626834654(66) \\
4.0 & 20.6176422799 & 0.00044610978040(10) & 0.868344146267 & 1.00081735844(22) \\
4.2 & 21.1006227204 & 0.00034986920344(17) & 0.873724726449 & 1.00097331854(48) \\
4.4 & 21.5727132542 & 0.00027534956853(18) & 0.878681053504 & 1.00110120175(65) \\
4.6 & 22.0346228387 & 0.00021742774407(18) & 0.883261585958 & 1.00120611782(85) \\
4.8 & 22.4869863736 & 0.00017224167492(22) & 0.887507647628 & 1.0012921290(13) \\
5.0 & 22.9303751332 & 0.00013686694959(23) & 0.891454698375 & 1.0013624918(17) \\
6.0 & 25.0292113876 & 0.000045230163299(35) & 0.907646988424 & 1.00155646671(77) \\
7.0 & 26.9645522937 & 0.000015896511352(15) & 0.919627914072 & 1.00160464622(95) \\
8.0 & 28.7696159716 & 0.0000058853324245(20) & 0.928853395270 & 1.00158816763(35) \\
\end{tabular}
\end{ruledtabular}
\end{table}